\pdfoutput=1
\documentclass[preprint,amsmath,amssymb,aps]{revtex4-2}
\usepackage{graphicx}
\usepackage{soul}
\usepackage{xcolor}
\usepackage{hyperref}

\setcitestyle{authoryear,round,aysep={,},yysep={,},citesep={;}}

\definecolor{asalinkcolor}{cmyk}{1,.5,0,0}
\hypersetup{
    colorlinks=true,
    linkcolor=asalinkcolor,
    citecolor=asalinkcolor,
    filecolor=asalinkcolor,
    urlcolor=asalinkcolor,
}

\providecommand{\dodoi}[1]{doi: \href{https://doi.org/#1}{\nolinkurl{#1}}}

\begin{document}

\title{A microstructure-informed continuum model for nonlinear resonant dynamics and slow recovery in granular rock}

\author{Ryley G. Hill}
\email{rghill@lanl.gov}
\affiliation{EES-17 National Security Earth Science, Los Alamos National Laboratory, Los Alamos, New Mexico 87545, USA}

\author{Robert A. Guyer}
\affiliation{EES-17 National Security Earth Science, Los Alamos National Laboratory, Los Alamos, New Mexico 87545, USA}
\altaffiliation{Also at: Department of Physics, University of Nevada, Reno, Nevada 89557, USA.}

\author{Paul A. Johnson}
\author{Zhou Lei}
\author{Christopher W. Johnson}
\affiliation{EES-17 National Security Earth Science, Los Alamos National Laboratory, Los Alamos, New Mexico 87545, USA}

\begin{abstract}
Granular rocks and microcracked solids exhibit pronounced nonlinear mesoscopic elastic behavior at dynamic strain amplitudes exceeding $\sim 10^{-6}$, characterized by amplitude-dependent resonance frequency softening, asymmetric peak bending, recoverable hysteresis, and slow recovery following dynamic conditioning. Connecting grain-scale heterogeneity to macroscopic acoustic observables in a continuum finite element setting remains challenging without prescribing discrete frictional or crack-contact laws. Here, a microstructure-informed two-dimensional continuum framework is developed in which stiff, linearly elastic crystalline grains are embedded within a compliant, nonlinear intergranular phase derived from a micro-computed tomography image of Berea sandstone. The intergranular phase is governed by a sixth-order volumetric Landau strain-energy density coupled to a rate-dependent internal conditioning variable that explicitly separates rapid acoustic equilibration from slower state evolution. Simulated nonlinear resonant ultrasound spectroscopy and pump-probe protocols reproduce the transition from linear resonance to amplitude-dependent softening, leftward peak asymmetry, and gradual post-excitation frequency recovery. Because the nonlinear and history-dependent response is localized to the compliant intergranular matrix within a continuum strain-energy formulation, heterogeneous stress focusing and bulk modulus softening emerge directly from the grain-boundary architecture, providing a computationally tractable physical-acoustics model for wave--material interactions in heterogeneous solids.
\end{abstract}

\maketitle

\section{Introduction}
Granular rocks and microdamaged solids constitute a broad class of heterogeneous media that exhibit pronounced nonlinear mesoscopic elastic (NME) behavior under both quasistatic loading \citep{Walsh1965,Walsh1965Poisson,Brace1966,zimmerman1990compressibility,Jaeger2007} and dynamic acoustic excitation at strain amplitudes $\varepsilon \gtrsim 10^{-6}$ \citep{WinklerNur,Johnson1987,guyer1999nonlinear}.
Unlike homogeneous monocrystalline solids, these materials consist of stiff mineral grains, pores, microcracks \citep{Brace1966}, and, in sedimentary rocks, compliant diagenetic cement phases at grain boundaries \citep{Bathurst1975}.
Sandstones were among the earliest porous solids in which dynamic NME phenomena were systematically characterized, alongside damaged ceramics, concrete, granular bead packs, and composites \citep{guyer2009nonlinear}.
When excited by acoustic waves above a characteristic strain threshold ($\varepsilon \sim 10^{-6}$), NME materials display three experimental hallmarks: (1) stress--strain hysteresis, (2) a reversible reduction in effective elastic modulus during dynamic forcing termed \textit{conditioning}, and (3) a gradual post-excitation recovery of the elastic modulus over time termed \textit{slow dynamics} \citep{ten1996slow,guyer2009nonlinear}.

In physical acoustics, these behaviors are typically interrogated using resonant bar (or resonant column) experiments, Nonlinear Resonant Ultrasound Spectroscopy (NRUS), and pump-probe protocols such as Dynamic Acousto-Elastic Testing (DAET) \citep{johnson1996resonance,ten1996slow,Pasqualini2007,Riviere_JGR_2015}.
In a resonant bar or NRUS experiment, a cylindrical or prismatic specimen is harmonically driven across its fundamental longitudinal, flexural, or torsional standing-wave mode at progressively increasing excitation amplitudes.
In a linear elastic solid, the resonance frequency $f_0$ and quality factor $Q$ remain invariant with drive level.
In an NME solid, increasing the dynamic strain amplitude causes the resonance peak to shift downward in frequency ($\Delta f / f_0 < 0$) and tilt asymmetrically toward lower frequencies (\textit{peak bending}), reflecting strain-amplitude-dependent softening of the effective modulus.
To isolate the time-dependent evolution of the internal material state, pump-probe experiments combine two acoustic excitations: a high-amplitude \textit{pump} wave ($\varepsilon > \varepsilon_T$, where $\varepsilon_T$ is the nonlinear strain threshold) that drives the material into a softened, conditioned non-equilibrium steady state (NESS), and a weak \textit{probe} wave ($\varepsilon \ll \varepsilon_T$) that continuously tracks the resonance frequency or wave speed during conditioning and subsequent relaxation without perturbing the underlying elastic state \citep{ten1996slow,guyer2009nonlinear}.

The physical origin of NME behavior lies in the high compliance contrast between the stiff load-bearing framework (``hard'' crystalline grains) and localized ``soft'' mesoscopic defects, such as compliant grain contacts, microcracks, asperities, and intergranular cement layers \citep{mccall1994equation,ostrovsky2000mechanism,van2002influence}.
Laboratory measurements have documented amplitude-dependent softening, hysteresis, and slow relaxation across a wide spectrum of consolidated and unconsolidated materials \citep[e.g.,][]{Johnson1987,johnson1996resonance,Ulrich2002,JohnsonSutin,van2006characterization,Pasqualini2007,Tournat2009,Riviere_JGR_2015,Gallot2015,Remillieux2016,zaitsev2017,Brum2019,Shokouhi_GRL_2020,Kober2023,Lebedev2024}.
This macroscopic behavior deviates sharply from 
in monocrystalline or homogeneous solids \citep{Brace1966,guyer2009nonlinear,darling2004neutron}.
In weakly cemented sandstones such as Berea sandstone, neutron diffraction and acoustic studies indicate that the macroscopic nonlinearity and hysteresis are predominantly governed by deformation concentrated within the compliant intergranular regions, whereas the quartz grains themselves deform linearly \citep{darling2004neutron}. 

Accordingly, we focus on elastic wave induced deformation concentrated along mesoscale intergranular interfaces in a two-phase sandstone representation that produces modulus softening, hysteresis, memory, and history-dependent slow recovery \citep{guyer2009nonlinear,ten1996slow,darling2004neutron}.
Although individual candidate mechanisms at contacts have been extensively analyzed, multiple interacting microscale processes often operate simultaneously, making it difficult to assign macroscopic acoustic signatures to a single defect mechanism.
Nevertheless, recent theoretical and constitutive developments have achieved strong agreement with laboratory observations \citep{zeman2025distribution,YORITOMO2025,Sens-Schonffelder,merodio2025constitutive}.

Numerical modeling of NME phenomena has historically followed two complementary directions.
Phenomenological approaches, beginning with the Preisach--Mayergoyz (PM) space formalism, represent the solid as an ensemble of hysteretic mesoscopic elastic units with distributed switching thresholds \citep{mccall1994equation,scalerandi2003local,guyer2009nonlinear}.
These statistical descriptions reproduce memory effects, nonlinear attenuation, and harmonic generation without specifying a unique microphysical contact law.
Conversely, mechanistic models explicitly formulate grain-contact mechanics, rough-crack adhesion, relaxation kinetics across microfracture populations, or thermally activated bistable asperity contacts \citep{Lebedev_AP_2014,Snieder_GJI_2016,Sens-Schonffelder,Vakhnenko_PR_2007,Zaitsev2014SlowRelaxation,zeman2025distribution,YORITOMO2025}.

Recently, \citet{weaver2026parametric} conducted a comprehensive parametric comparison of these leading slow dynamic formulations \citep{Sens-Schonffelder,zeman2025distribution,YORITOMO2025} against laboratory pump-probe measurement in Berea sandstone, concrete, and single-bead contacts. 
The results are instrumental in rationalizing conditioning and recovery scaling laws.
Crucially, however, they operate as zero-dimensional rate equations driven by a kinemeatically prescribed scalar strain history input.
This omits inertial momentum balance ($\rho\ddot{u}_i = \sigma_{ij,j}$), wave propagation, and spatial stress redistribution.
Consequently, prior slow-dynamic models do not capture the momentum coupled feedback between wave propagation and heterogeneous stress focusing across realistic grain microstructure which we are motivated by.

Furthermore, while these approaches have been instrumental in interpreting experimental data, they typically homogenize the spatial structure or impose discrete contact laws that become computationally prohibitive when resolving thousands of frictional interfaces on high-resolution finite element meshes \citep{zimmerman1990compressibility,david2012sliding}.
Because the exact microphysical balance between normal contact compliance, adhesion, and shear slip remains an open question in complex rocks—perhaps even for idealized systems such as a single spherical glass-bead \citep{yoritomo2020slow}—our approach remains intentionally mechanism agnostic at the micromechanical scale.
Instead, we represent the collective mechanical behavior of the compliant interfacial regions as an effective continuum intergranular phase embedded within an explicitly resolved grain microstructure.

This study extends our prior quasistatic microstructure-informed framework \citep{hill2025material} to the dynamic acoustic regime.
Whereas the quasistatic formulation captured stress-strain hysteresis and end-point memory under slow cyclic loading, resolving dynamic NRUS and pump-probe behavior requires introducing a rate-dependent internal state variable that separates rapid acoustic oscillations from slower conditioning time scales.
By embedding a sixth-order volumetric Landau strain energy potential coupled with an internal conditioning variable directly within the intergranular elements of a micro-computed tomography (micro-CT) mesh, the model resolves amplitude dependent resonance shifts, asymmetric peak bending, non-equilibrium steady states, and post-pump frequency recovery without prescribing discrete contact or slip algorithms.

\section{Dynamics of Rock Elasticity}
To motivate the continuum finite element formulation, we first review the dynamics of mesoscopic elastic elements within a one-dimensional effective-medium framework \citep[see][for broader reviews of effective medium theory]{torquato1991random,berryman1995mixture}.
We classify the relaxation response of these elements into \textit{fast} and \textit{slow} regimes, derive the resulting quasistatic and frequency-dependent compliance spectra, and contrast this behavior quantitatively against classical linear viscoelasticity.
We then project the continuum equations of a nonlinear resonant bar onto its fundamental mode to illustrate linear fast dynamics, nonlinear fast dynamics (peak bending), and slow dynamics driven by either external environmental fields or internal strain conditioning.
Each analytical stage is accompanied by numerical scripts available in the open repository \citep{HillZenodoDynamic}.

\subsection{Linear Dynamics of Elastic Elements}
Effective medium theory relates the macroscopic deformation of a heterogeneous solid to an ensemble of $N$ idealized mesoscopic elastic elements that store and dissipate mechanical energy across compliant grain contacts, microcracks, and intergranular phases \citep{guyer2009nonlinear}.
When the ensemble is subjected to a macroscopic stress $\sigma(t)$, the macroscopic strain $\varepsilon(\sigma)$ is given by the ensemble average over the individual element strains $\varepsilon_i(\sigma)$ ($i = 1, \dots, N$):
\begin{equation}
    \varepsilon(\sigma) = \frac{1}{N} \sum_{i=1}^{N} \varepsilon_i(\sigma), \label{eq:lom}
\end{equation}
where each element obeys a first-order linear relaxation equation \citep{lomnitz1956creep,lomnitz1957linear}:
\begin{equation}\label{eq:ee}
    \frac{d\varepsilon_i}{dt} = -\frac{1}{\tau_{\varepsilon_i}}\left(\varepsilon_i - \frac{\sigma}{M}\right).
\end{equation}
Here, $t$ is time, $\tau_{\varepsilon_i}$ is the characteristic relaxation time of the $i$-th element, and $M$ is a reference elastic modulus shared by each element.
Assigning a uniform modulus $M$ across all elements in Eq.~\eqref{eq:ee} isolates the microstructural heterogeneity entirely within the relaxation time distribution $\tau_{\varepsilon_i}$ without loss of generality.
In a more general system with specific element moduli $M_i$, variations in local compliance $1/M_i$ simply rescale the weight associated with each timescale $\tau_{\varepsilon_i}$ in the ensemble sum.

\subsubsection{Example: Quasistatic Response}
\begin{figure}[ht]
    \centering
    \includegraphics[width=1.1\linewidth]{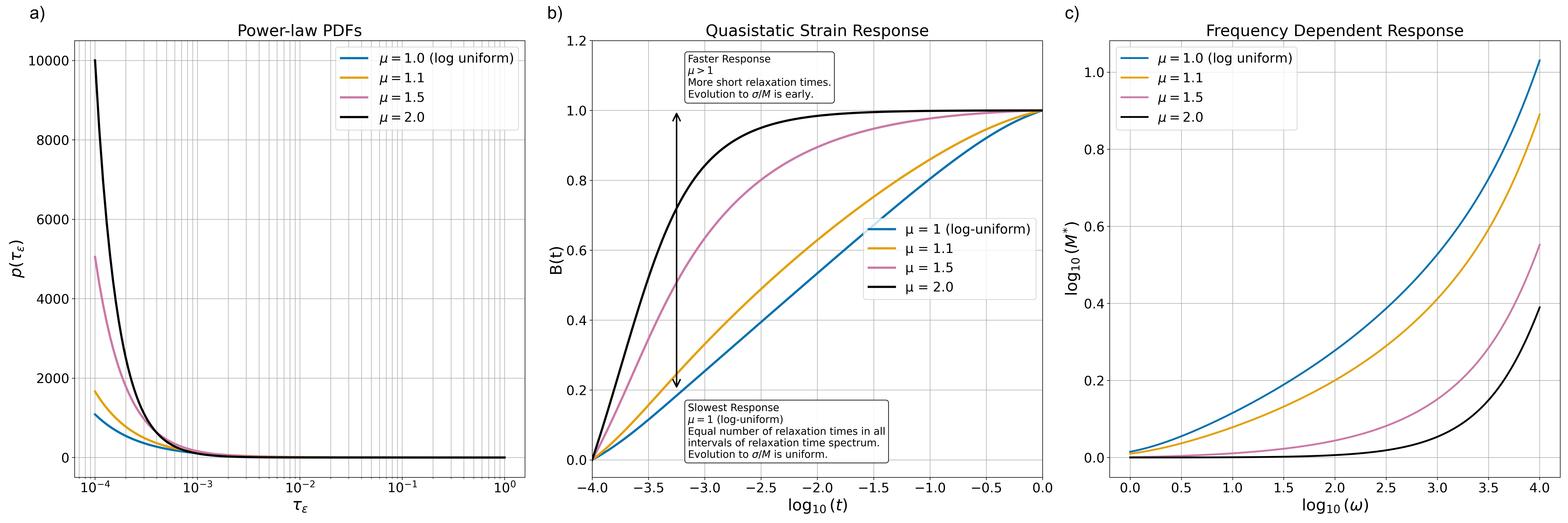}
    \caption{Characterization of the power-law relaxation spectrum under quasistatic and dynamic conditions. (a) Probability density function $\rho(\tau_{\varepsilon})$ for varying exponents $\mu$ over the interval $[\tau_{\varepsilon_{\min}}=10^{-4}, \tau_{\varepsilon_{\max}}=1]~\mathrm{s}$. The boundary case $\mu=1$ represents a log-uniform distribution corresponding to the slowest spectrum of relaxation times $\tau_{\varepsilon}$; as $\mu$ increases, the distribution shifts toward faster (shorter) relaxation times. (b) Normalized quasistatic strain response $B(t)$ confined to the same spectral interval, normalized such that $B(\tau_{\varepsilon_{\min}})=0$ ($\varepsilon \to 0$ for $t \ll \tau_{\varepsilon_{\min}}$) and $B(\tau_{\varepsilon_{\max}})=1$ ($\varepsilon \to \sigma_0/M$ for $t \gg \tau_{\varepsilon_{\max}}$). The mild deviation from linearity for the $\mu=1$ curve (blue) near the boundaries arises from kernel roll-off while maintaining logarithmic linearity in the interior. (c) Frequency-dependent complex stiffness $M^*(\omega)$, illustrating effective softening at lower drive frequencies.}
    \label{fig:1}
\end{figure}

The quasistatic creep response of the ensemble to a step stress of amplitude $\sigma_0$ applied at $t = 0$ is obtained using the Heaviside unit step function $H(t)$:
\begin{align}
    \sigma(t) &= \sigma_0 H(t), \qquad H(t) =
    \begin{cases}
        0, & t < 0, \\
        1, & t \ge 0,
    \end{cases} \label{eq:heaviside} \\
    \varepsilon_i(t) &= \frac{\sigma_0}{M} \left(1 - e^{-t/\tau_{\varepsilon_i}}\right), \label{eq:ith} \\
    \varepsilon(t,\sigma_0) &= \frac{\sigma_0}{M}\frac{1}{N}\sum_{i=1}^N\left(1-e^{-t/\tau_{\varepsilon_i}}\right). \label{eq:ith2}
\end{align}
In the continuum limit ($N \to \infty$), the discrete relaxation times $\tau_{\varepsilon_i}$ are described by a probability density function $\rho(\tau_{\varepsilon})$ supported on the interval $[\tau_{\varepsilon_{\min}}, \tau_{\varepsilon_{\max}}] = [10^{-4}, 1.0]~\mathrm{s}$ according to a power-law spectrum:
\begin{align}
    \rho(\tau_{\varepsilon}) &= \frac{C}{\tau_{\varepsilon}^\mu}, \\
    \int_{\tau_{\varepsilon_{\min}}}^{\tau_{\varepsilon_{\max}}} \rho(\tau_{\varepsilon})\, d\tau_{\varepsilon} &= 1,
\end{align}
where $C$ is the normalization constant and $\mu$ is the power-law distribution exponent.
This relaxation spectrum governs the functional form of time-dependent recovery \citep{ten1996slow,tencate2000universal,guyer2009nonlinear}.
In real rocks, the total distribution takes the form $q(\tau_{\varepsilon}) = (1-f)\delta(\tau_{\varepsilon}) + f \rho(\tau_{\varepsilon})$, where $\delta(\tau_{\varepsilon})$ is the Dirac delta function representing the fraction $(1-f)$ of elastic elements that respond instantaneously, while the fraction $f$ undergoes delayed relaxation \citep{guyer2009nonlinear}.
Evaluating the normalization integral yields two analytical regimes for $C$:
\begin{align}
    \mu = 1:\quad C &= \frac{1}{\ln(\tau_{\varepsilon_{\max}}/\tau_{\varepsilon_{\min}})} \quad (\text{log-uniform}), \\
    \mu \neq 1:\quad C &= \frac{1-\mu}{\tau_{\varepsilon_{\max}}^{1-\mu}-\tau_{\varepsilon_{\min}}^{1-\mu}}.
\end{align}
Figure~\ref{fig:1}(a) illustrates $\rho(\tau_{\varepsilon})$ across $\tau_{\varepsilon} \in [\tau_{\varepsilon_{\min}}, \tau_{\varepsilon_{\max}}]$ for several values of $\mu$.

Defining the Prony relaxation basis function $B_i(t) = 1 - e^{-t/\tau_{\varepsilon_i}} \in [0, 1]$, which measures the fraction of relaxation completed by element $i$ at elapsed time $t$ ($B_i(0)=0$ unrelaxed; $B_i(\infty)=1$ fully relaxed), the normalized ensemble strain response $B(t) = \frac{1}{N}\sum_{i=1}^N B_i(t)$ is written in integral form via Eqs.~\eqref{eq:ith}--\eqref{eq:ith2} as
\begin{equation}\label{eq:distribution}
    \frac{\varepsilon(t,\sigma_0) M}{\sigma_0} = B(t) = \int_{\tau_{\varepsilon_{\min}}}^{\tau_{\varepsilon_{\max}}}\rho(\tau_{\varepsilon}) \left(1-e^{-t/\tau_{\varepsilon}}\right) d\tau_{\varepsilon}.
\end{equation}
Figure~\ref{fig:1}(b) plots $B(t)$ versus $\log_{10}(t)$.
For observation times $t \ll \tau_{\varepsilon_{\min}}$, no elements have relaxed ($B(t) \to 0$), whereas for $t \gg \tau_{\varepsilon_{\max}}$, all elements have equilibrated ($B(t) \to 1$).
Within the interior spectral window $\tau_{\varepsilon_{\min}} \ll t \ll \tau_{\varepsilon_{\max}}$, the log-uniform distribution ($\mu = 1$) produces a strain response that grows linearly with $\log(t)$.

\subsubsection{Example: Frequency-Dependent Response}
When the ensemble in Eq.~\eqref{eq:lom} is driven by a steady-state harmonic stress $\sigma(t) = \sigma_0 \sin(\omega t)$ at angular frequency $\omega$, the steady-state strain of the $i$-th element after transients decay is
\begin{align}
    \varepsilon_i(t) &= a_i \sin (\omega t) + b_i \cos (\omega t), \\
    a_i &= \frac{1}{1+(\omega \tau_{\varepsilon_i})^2}\frac{\sigma_0}{M}, \qquad
    b_i = \frac{-\omega \tau_{\varepsilon_i}}{1+(\omega \tau_{\varepsilon_i})^2}\frac{\sigma_0}{M}.
\end{align}
Here $a_i$ and $b_i$ are the in-phase (storage) and out-of-phase (loss) strain amplitudes, respectively.
Expressing the harmonic fields in complex notation ($\hat{\sigma}$ and $\hat{\varepsilon}$) yields the effective complex compliance $J^*(\omega)$ and effective complex modulus $M^*(\omega)$ (derived in Appendix~\ref{appendix:a}):
\begin{align}
    \frac{1}{J^*(\omega)} &= M^*(\omega) = M_1(\omega) + iM_2(\omega) = \frac{\hat{\sigma}}{\hat{\varepsilon}}, \\
    J^{*}(\omega) &= \int_{\tau_{\varepsilon_{\min}}}^{\tau_{\varepsilon_{\max}}} \rho(\tau_{\varepsilon}) J^*(\omega,\tau_{\varepsilon})\, d\tau_{\varepsilon} = \frac{1}{M}\int_{\tau_{\varepsilon_{\min}}}^{\tau_{\varepsilon_{\max}}} \frac{\rho(\tau_{\varepsilon})}{1 + i\omega\tau_{\varepsilon}}\, d\tau_{\varepsilon}, \label{eq:Jstar_int}
\end{align}
where $M_1(\omega) = \operatorname{Re}[M^*(\omega)]$ is the storage modulus and $M_2(\omega) = \operatorname{Im}[M^*(\omega)]$ is the loss modulus.

As shown in Fig.~\ref{fig:1}(c), $|M^*(\omega)|$ decreases as $\omega \to 0$.
In this low frequency limit, the characteristic timescale separating ``slow'' ($\mu=1.0$) and ``fast'' ($\mu=2.0$) responses diverges, such that an increasing fraction of the distributed elements can relax and respond in phase with the applied oscillatory drive.
In other words the faster distribution is essentially more in phase with the drive for lower frequencies.

At high frequencies ($\omega \tau_{\varepsilon_{\min}} \gg 1$), the slow elements cannot follow the rapid stress oscillations and remain effectively frozen, rendering the medium stiff.
As $\omega$ decreases, progressively slower elements relax in phase with the drive, increasing the total strain per unit stress and reducing the effective stiffness.
Consequently, achieving a given compliance level (e.g., $\log_{10}|M^*| = 0.2$) requires a much lower frequency for the broad log-uniform distribution ($\mu = 1.0$, $\log_{10}\omega \approx 1.5$) than for a fast-weighted distribution ($\mu = 2.0$, $\log_{10}\omega \approx 3.6$).

\subsubsection{Comparison: Viscoelastic Relaxation}
The linear frequency-dependent compliance in Eq.~\eqref{eq:Jstar_int} is mathematically analogous to classical generalized linear viscoelastic (LVE) formulations, such as the extended Burgers or continuous Prony-series models \citep{minster1981model,jackson2002grain,nowick2012anelastic}.
Both utilize a continuous spectrum of relaxation times which is not unique to either and similar to Eq.~\eqref{eq:distribution} based on a relaxation kernel that is derived from Eq.~\eqref{eq:lom} \citep{lomnitz1956creep,lomnitz1957linear}.

In a generalized LVE solid with instantaneous elastic compliance $J_0$, the effective complex modulus is given quantitatively by
\begin{equation}\label{eq:M_LVE}
    M_{\mathrm{LVE}}^*(\omega) = \left[ J_0 + \frac{1}{M}\int_{\tau_{\varepsilon_{\min}}}^{\tau_{\varepsilon_{\max}}} \frac{\rho(\tau_{\varepsilon})}{1 + i\omega\tau_{\varepsilon}}\, d\tau_{\varepsilon} \right]^{-1}.
\end{equation}
Equation~\eqref{eq:M_LVE} accounts for frequency dependent modulus dispersion ($\partial |M_{\mathrm{LVE}}^*|/\partial \omega > 0$) and linear viscoelastic attenuation defined by the inverse quality factor $Q_{\mathrm{LVE}}^{-1}(\omega) = \operatorname{Im}[M_{\mathrm{LVE}}^*(\omega)]/\operatorname{Re}[M_{\mathrm{LVE}}^*(\omega)]$.
However, $M_{\mathrm{LVE}}^*(\omega)$ is strictly independent of the dynamic strain amplitude $\varepsilon$:
\begin{equation}
    \frac{\partial M_{\mathrm{LVE}}^*(\omega)}{\partial |\varepsilon|} = 0 \quad \Longrightarrow \quad \frac{\Delta f}{f_0}\bigg|_{\mathrm{LVE}} = 0.
\end{equation}

However, because the stress amplitude $\sigma_0$ cancels out when forming the
  ratio $\hat{\sigma}/\hat{\varepsilon}$ in Eq.\eqref{eq:Jstar_int}, $M_{\mathrm{LVE}}^*(\omega)$ contains no dependence on
  stress or strain amplitude:
    \begin{equation}
        \frac{\partial M_{\mathrm{LVE}}^*(\omega)}{\partial |\varepsilon|} = 0 \quad
  \Longrightarrow \quad \frac{\Delta f}{f_0}\bigg|_{\mathrm{LVE}} = 0.
    \end{equation}
Consequently, in the stress-strain relation $\hat{\varepsilon}(\omega) = \sigma_0 / M_{\mathrm{LVE}}^*(\omega)$, doubling the applied stress amplitude $\sigma_0$ simply doubles the strain amplitude $|\hat{\varepsilon}(\omega)|$ without altering $M_{\mathrm{LVE}}^*(\omega)$, shifting the resonance frequency, or distorting the symmetric Lorentzian peak shape.

In contrast, the NME formulation developed below introduces an effective modulus $M_{\mathrm{NME}}^*(\omega, \varepsilon, \gamma_{SD}(t))$ whose real part decreases with both instantaneous strain amplitude (via higher-order Landau anharmonicity) and prior strain history (via the conditioning state variable $\gamma_{SD}(t)$), directly producing the amplitude dependent frequency shifts $\Delta f / f_0 < 0$ and logarithmic recovery observed in NRUS and pump-probe experiments.

\subsection{Behavior of a Resonant Bar}
We now connect these mesoscopic concepts to the standing-wave dynamics of a resonant bar.
At the mesoscale, a one-dimensional bar of length $L$ and density $\rho$ can be idealized as a chain of inertial masses coupled by nonlinear and history-dependent springs that converges to a continuum wave equation in the long-wavelength limit (derived in Appendix~\ref{appendix:b}).
Projecting the continuum longitudinal displacement field onto the fundamental resonant mode yields a reduced lumped-element equation of motion for the generalized modal displacement coordinate $u(t)$ \citep{guyer2009nonlinear}:
\begin{align}
    \ddot{u} + \frac{1}{\tau}\dot{u} &= F_{\mathrm{rest}}(u,t) + F_P(t) + F_p(t), \\
    \ddot{u} + \frac{1}{\tau}\dot{u} &= -\omega_0^2 \Big[\big(1+\gamma_{SD}(t)\big)au - bu^3 + cu^5 \Big] + F_P(t) + F_p(t). \label{eq:lumped}
\end{align}
Here, overdots denote time derivatives, $\tau$ is the characteristic mechanical damping timescale (related to the linear quality factor by $Q = \omega_0\tau/2$), $\omega_0$ is the reference natural angular frequency, and $F_{\mathrm{rest}}(u,t)$ is the modal restoring force per unit mass.
Within $F_{\mathrm{rest}}$, $a$ is the dimensionless linear stiffness factor ($\omega_0^2 a = k_0/m$, where $k_0$ is the unconditioned modal stiffness and $m$ is the effective modal mass), $b > 0$ and $c > 0$ are the cubic (softening) and quintic (re-hardening) Landau nonlinear restoring coefficients, and $\gamma_{SD}(t)$ is the slowly varying fractional change in linear stiffness.
The terms $F_P(t)$ and $F_p(t)$ denote the cyclic pump and probe forcing per unit mass, respectively.

Both $F_P(t)$ and $F_p(t)$ apply harmonic excitations of the form $A_0 \exp(-i\omega t)$ but are distinguished by their induced displacement (or strain) amplitude relative to the conditioning threshold $\varepsilon_T$ (represented in modal coordinates by $A_T$).
A \textit{probe} source $F_p(t)$ induces sub-threshold motion ($|u| < A_T$), leaving the internal elastic state unchanged ($\gamma_{SD} = 0$) so that it non-destructively samples the instantaneous resonance curve.
A \textit{pump} source $F_P(t)$ induces supra-threshold motion ($|u| > A_T$) that actively modifies the internal elastic state of the medium ($\gamma_{SD} \neq 0$).
Furthermore, slow modulation of $\gamma_{SD}(t)$ can arise from two distinct physical origins: an \textit{external source}, in which an exogenous environmental variable (such as temperature $T$ or fluid saturation $S$) alters the stiffness independently of the acoustic wave amplitude, or an \textit{internal source}, in which supra-threshold acoustic forcing ($|u| > A_T$) self-consistently conditions the intergranular contact network.
We illustrate these four regimes sequentially using reductions of Eq.~\eqref{eq:lumped}.

\subsubsection{Fast Dynamics: Linear}
\begin{figure}[ht]
    \centering
    \includegraphics[width=0.95\linewidth]{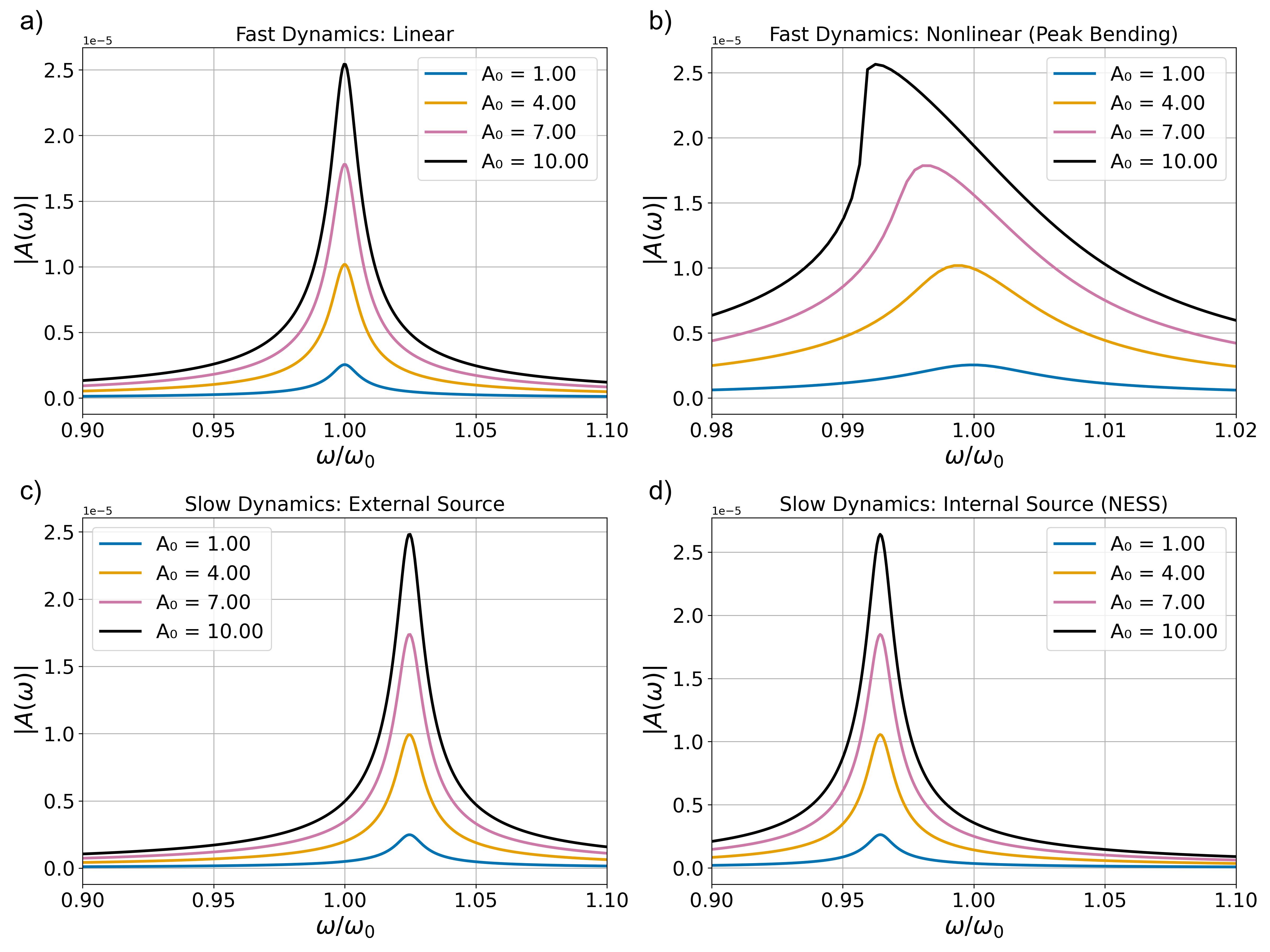}
    \caption{(a) Fast Dynamics: Linear. The response scales linearly with drive amplitude ($A(\omega)\propto A_0$), maintaining a fixed symmetric resonance peak. (b) Fast Dynamics: Nonlinear. Higher-order restoring terms ($A(\omega)\propto A_0[1+O(A_0^2)+O(A_0^4)+\dots]$) shift the resonance peaks to lower frequencies and introduce leftward asymmetry (\emph{peak bending}), a signature of modulus softening. (c) Slow Dynamics: External Source. An exogenous field (e.g., cooling temperature or drying saturation) shifts the linear resonance curve to higher frequency and slightly reduces peak amplitude due to stiffening. (d) Slow Dynamics: Internal Source. Supra-threshold driving conditions the internal state variable, shifting the steady-state resonance curves to lower frequencies as the medium softens.}
    \label{fig:2}
\end{figure}

Setting $F_P(t)=0$ (no pump), $b=c=0$ (no classical or Landau nonlinearity), $\gamma_{SD}(t)=0$ (no slow dynamics), and driving the bar with a weak probe $F_p(t)=A_0\exp(-i\omega t)$ yields the linear fast-dynamics response:
\begin{equation}
    u_p(t) = A(\omega)\exp(-i\omega t), \qquad A(\omega) = \frac{A_0}{a\omega_0^2-\omega^2-\frac{i\omega}{\tau}}.
\end{equation}
Because the complex response amplitude $A(\omega)$ is directly proportional to the drive amplitude $A_0$, the resonance curves $|A(\omega)|$ peak at the fixed frequency $\omega_{\mathrm{res}} = \omega_0\sqrt{a}$ for all drive levels [Fig.~\ref{fig:2}(a)].
Here, the term \textit{fast dynamics} refers to the rapid steady state oscillatory response at the acoustic drive period $2\pi/\omega$, evaluated over timescales short compared to any evolution of the wave response. Note, \textit{fast} here is not the same as previously discussed for elastic elements. The fast and slow response of elastic elements discussed previously refers to the distribution of relaxation times governing microstructural strain evolution. They represent the slow temporal evolution of the effective elastic modulus, phenomenologically represented in Eq.~\eqref{eq:lumped} as $\gamma_{SD}(t)$.

\subsubsection{Fast Dynamics: Nonlinear}
Retaining the cubic and quintic restoring terms ($b, c \neq 0$) while keeping $F_P(t)=0$ and $\gamma_{SD}(t)=0$ under harmonic forcing $F_p(t)=A_0\exp(-i\omega t)$ yields the nonlinear fast-dynamics response.
By harmonic balance, the steady-state displacement amplitude $A(\omega)$ at the fundamental frequency satisfies the implicit relation
\begin{equation}\label{eq:root}
    u_p(t) = A(\omega)\exp(-i\omega t), \qquad |A(\omega)| = \frac{A_0}{\sqrt{\left[\omega_0^2\left(a-\frac{3}{4}b|A(\omega)|^2+\frac{5}{8}c|A(\omega)|^4\right)-\omega^2\right]^2+\left(\frac{\omega}{\tau}\right)^2}},
\end{equation}
which is solved with a numerical root solver \citep{HillZenodoDynamic}.
The amplitude-dependent effective modal stiffness is $k_{\mathrm{eff}}(|A|) = m\omega_0^2\big(a - \frac{3}{4}b|A|^2 + \frac{5}{8}c|A|^4\big)$.
For moderate amplitudes where the cubic softening term $-\frac{3}{4}b|A|^2$ dominates, $k_{\mathrm{eff}}$ decreases most strongly near the resonance peak where $|A(\omega)|$ is largest, bending the resonance curve toward lower frequencies [Fig.~\ref{fig:2}(b)].

\subsubsection{Slow Dynamics: External Source}
\begin{figure}[ht]
    \centering
    \includegraphics[width=0.95\linewidth]{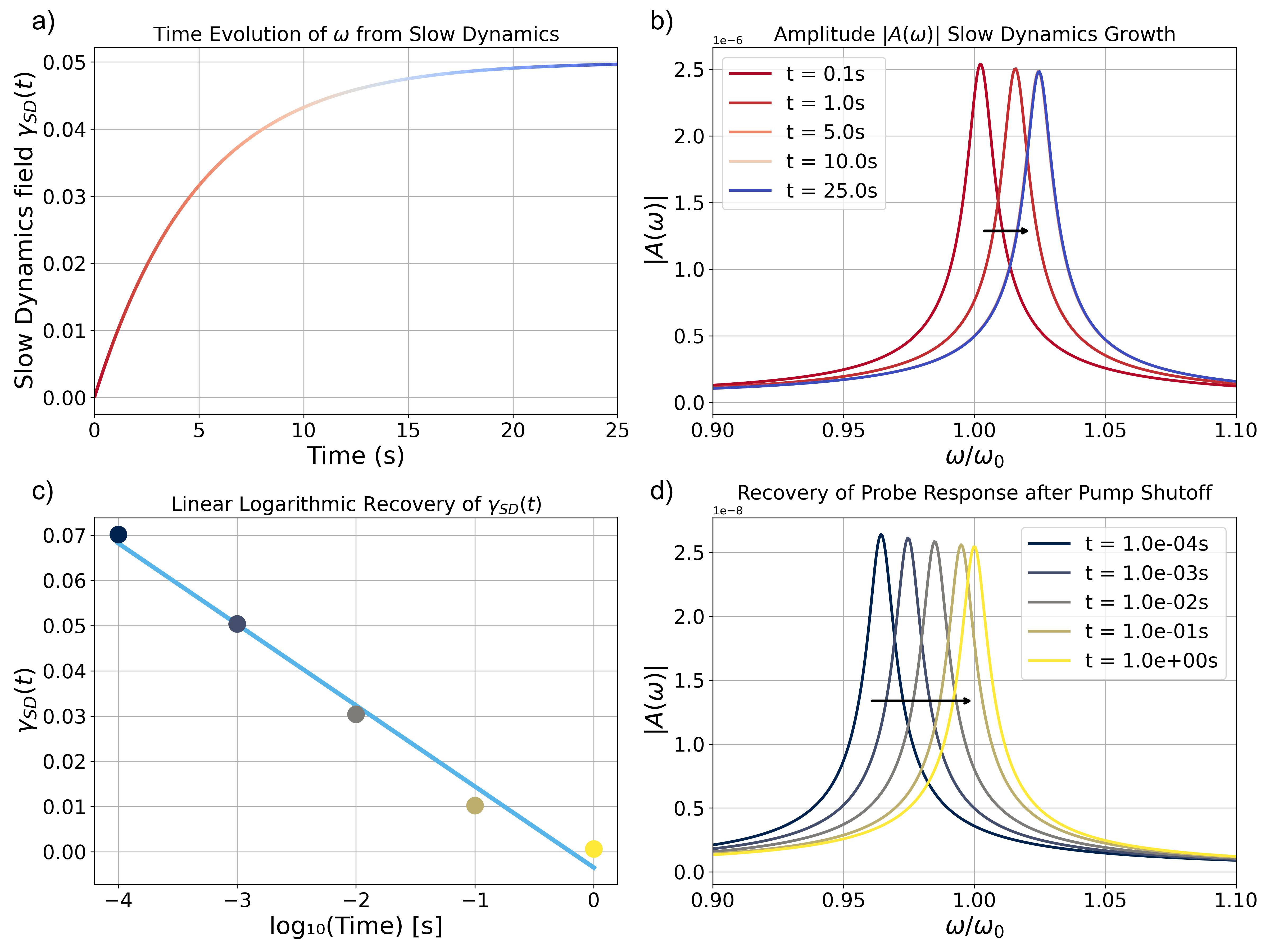}
    \caption{(a),(b) Slow Dynamics Evolution: External Source. (a) First-order exponential evolution of an externally driven stiffening field $\gamma_{SD}(t)$ (e.g., thermal cooling) toward steady state. (b) Corresponding upward migration of the probe resonance curve toward the new equilibrium state. (c),(d) Slow Dynamics Evolution: Internal Source. (c) Logarithmic recovery of the internal conditioning variable $\gamma_{SD}(t)$ following abrupt termination of a strong pump ($F_P(t)$). (d) Upward recovery of the weak-probe resonance curves from the conditioned state back toward the unconditioned equilibrium state.}
    \label{fig:3}
\end{figure}

Setting $F_P(t)=0$ and $b=c=0$ while allowing an exogenous environmental field to modulate $\gamma_{SD}(t) \neq 0$ under a weak probe $F_p(t)=A_0\exp(-i\omega t)$ gives
\begin{equation}
    u_p(t) = A(\omega)\exp(-i\omega t), \qquad A(\omega) = \frac{A_0}{a\omega_0^2[1+\gamma_{SD}(t)]-\omega^2-\frac{i\omega}{\tau}}.
\end{equation}
In this external-source regime, the acoustic wave does not cause the stiffness change; rather, the weak probe tracks a background modulus drift driven by ambient temperature $T$ or fluid saturation $S$ \citep{clark1980effect,ulrich2001observation,ulrich2004thermally,kim2014nonlinear}.
Modeling the environmental equilibration as a first-order relaxation toward an asymptotic value $\gamma_{\infty}(S,T)$ with characteristic time $\tau_{SD}(S,T) \gg \tau$,
\begin{align}
    \frac{\partial \gamma_{SD}}{\partial t} &= \frac{\gamma_{\infty}(S,T)-\gamma_{SD}}{\tau_{SD}(S,T)}, \\
    \gamma_{SD}(t) &= \gamma_{\infty}(S,T)\left(1-e^{-t/\tau_{SD}(S,T)}\right),
\end{align}
the instantaneous undamped resonance frequency evolves smoothly as $\omega_{\mathrm{res}}(t) = \omega_0\sqrt{a[1+\gamma_{SD}(t)]}$ [Figs.~\ref{fig:2}(c) and \ref{fig:3}(a),(b)]. A physical example that could reproduce this behavior, ignoring saturation, may be a cooling temperature effectively making the medium stiffer and shifting the resonance higher.

\subsubsection{Slow Dynamics: Internal Source}
In the internal-source regime, a strong pump excitation $F_P(t) \neq 0$ exceeds the conditioning threshold ($|A| > A_T$), causing the acoustic strain field itself to alter the internal contact state.
Isolating this conditioning effect with $b=c=0$ yields the steady-state response at each sustained drive amplitude:
\begin{equation}
    u_P(t) = A(\omega)\exp(-i\omega t), \qquad A(\omega) = \frac{A_0}{a\omega_0^2[1-X_{SS}(|A|)]-\omega^2-\frac{i\omega}{\tau}},
\end{equation}
where $X_{SS}(|A|) > 0$ denotes the conditioned non-equilibrium steady-state (NESS) value of the internal softening variable $\gamma_{SD}(t)$ at response amplitude $|A|$ [Fig.~\ref{fig:2}(d)].

This amplitude-dependent conditioning fundamentally distinguishes NME slow dynamics from linear viscoelastic relaxation [Eq.~\eqref{eq:M_LVE}].
In linear viscoelasticity, relaxation times govern frequency dispersion and dissipation, but the material stiffness is unaffected by excitation amplitude.
In NME slow dynamics, supra-threshold vibration reversibly modifies the intergranular stiffness through $\gamma_{SD}(t)$, driving the solid into a metastable NESS that persists only while forcing is maintained and relaxes back toward zero once the pump is removed.

Experimentally and numerically, resolving NESS conditioning requires a strict separation of timescales, $\tau_{SD} \gg \tau$: the mechanical oscillator rings up or rings down to its harmonic steady state over a few damping times $\tau$, whereas the internal variable $\gamma_{SD}(t)$ evolves slowly on the timescale $\tau_{SD}$ \citep{ten1996slow}.
If $\tau_{SD}$ were comparable to $\tau$, internal state evolution would be entangled with transient mechanical ring-down.

Numerous experimental studies across sandstones, damaged solids, and unconsolidated or single-contact glass beads have demonstrated that once the conditioning pump is terminated, the resonance frequency recovers approximately linearly with the logarithm of elapsed time, $\Delta f / f_0 \propto \log(t)$, over several decades \citep{johnson1996resonance,ten1996slow,tencate2000universal,JohnsonSutin,Jia2011,Riviere_JGR_2015,shokouhi2017slow,yoritomo2020slow,weaver2023slow,YORITOMO2025}.
Inferring the underlying relaxation spectrum from pump-probe data shows that early recovery reflects a superposition of exponential decays that collectively produce $\log(t)$ behavior across intermediate times \citep{Riviere_JGR_2015,shokouhi2017slow}.
Figures~\ref{fig:3}(c) and \ref{fig:3}(d) illustrate this pump-probe recovery protocol for the lumped-mode bar using $\gamma_{SD}(t) = X_{SS} - a_0 \log(t)$ ($a_0 = 0.02$) after pump termination.

\section{Modeling Nonlinear Mesoscale Elasticity}
\subsection{Numerical Method}
To extend these concepts to a realistic heterogeneous microstructure, we solve the two-dimensional equations of dynamic continuum elastodynamics under plane-strain conditions using the finite element method (FEM).
The governing momentum balance and hyperelastic stress relation in the solid domain $\Omega \subset \mathbb{R}^2$ with boundary $\partial\Omega$ are
\begin{equation} \label{eq:dynamic}
    \rho \ddot{u}_i + \beta \dot{u}_i = \sigma_{ij,j} + f_i \quad \text{in } \Omega,
\end{equation}
\begin{equation} \label{eq:sed}
    \sigma_{ij} = \frac{\partial {\cal E}}{\partial \varepsilon_{ij}},
\end{equation}
where $\rho$ is the local mass density, $u_i$ is the displacement vector, $\sigma_{ij}$ is the Cauchy stress tensor, $\varepsilon_{ij} = \frac{1}{2}(u_{i,j} + u_{j,i})$ is the infinitesimal strain tensor, $f_i = 0$ is the body force per unit volume, $\mathcal{E}$ is the strain-energy density, and $\beta \dot{u}_i$ is a Rayleigh-type mass-proportional damping term introduced to suppress spurious high-frequency mesh oscillations and reach steady-state oscillation efficiently.
The two-dimensional finite element mesh is generated from a micro-CT scan of Berea sandstone \citep{herring2019topological} using the \textsc{Grain2Mesh} software package \citep{hill2025grain2mesh}.
The explicit time-domain elastodynamic equations are solved using the continuum finite element limit of the combined finite--discrete element method (FDEM) implemented in the Hybrid Optimization Software Suite (\textsc{HOSS}) \citep{munjiza2004combined,munjiza2011computational,munjiza2015large}.

\subsection{Problem Design and Constitutive Formulation}
\begin{figure}[ht]
    \centering
    \includegraphics[width=0.95\linewidth]{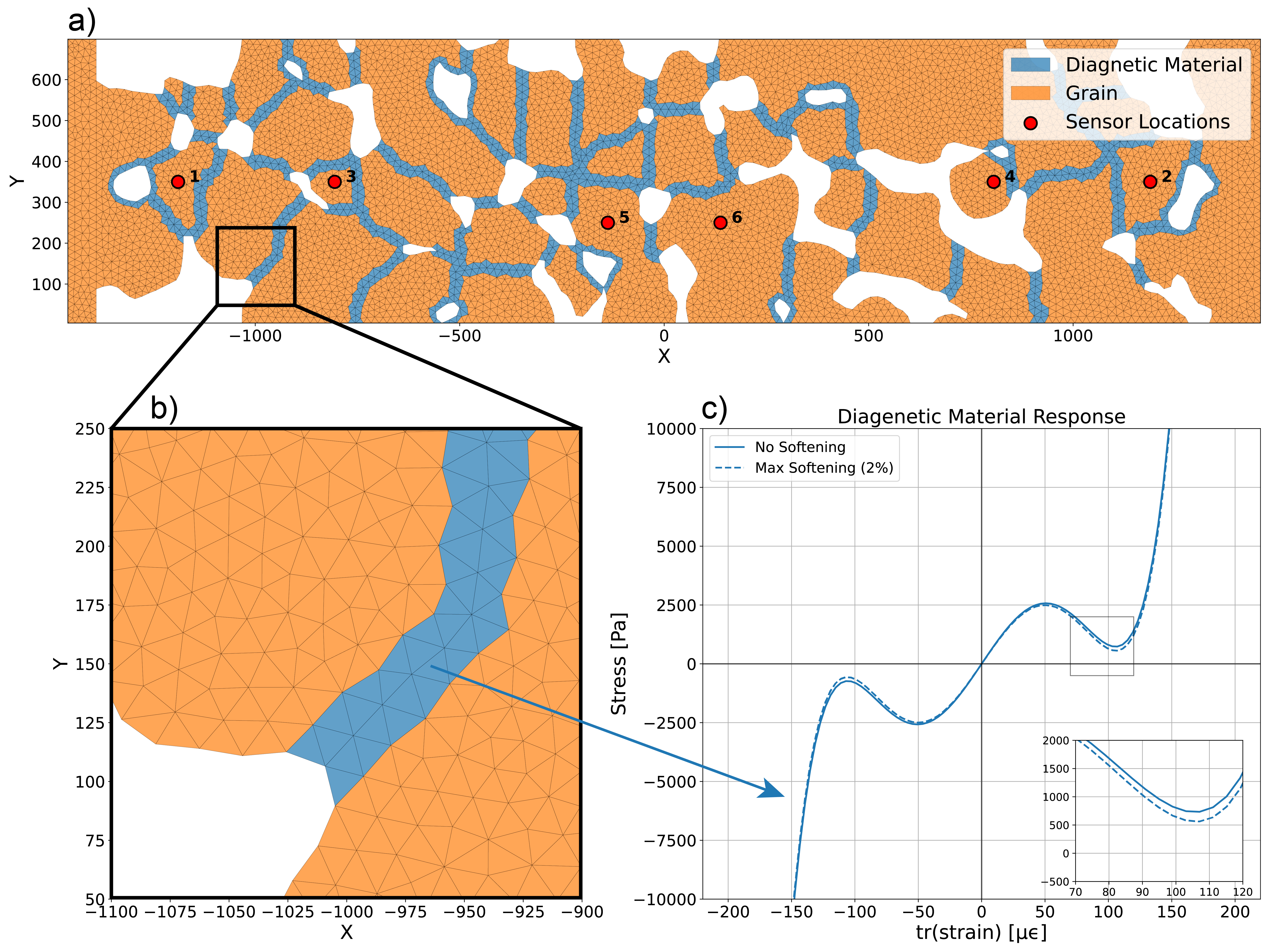}
    \caption{Numerical domain and intergranular constitutive response. (a) Two-dimensional Berea sandstone bar mesh with aspect ratio $\approx 1:4$ ($W \approx 700~\mu\mathrm{m}$, $L \approx 2800~\mu\mathrm{m}$). Linearly elastic quartz grains are colored orange, the compliant nonlinear intergranular diagenetic phase is colored blue, and dry pores are white. Six virtual sensors are marked by red circles; macroscopic bulk strain is measured between sensors 1 and 2. (b) Magnified view of an intergranular contact region showing the finite element discretization. (c) Volumetric stress--strain relation of the intergranular diagenetic phase [Eq.~\eqref{eq:sigma_D}], illustrating the softening valley around $|\operatorname{tr}(\varepsilon)| \sim 50\text{--}150~\mu\varepsilon$ and the maximum $2\%$ conditioning shift ($\gamma_{\max} = 0.02$, dashed blue curve).}
    \label{fig:4}
\end{figure}

Berea sandstone (Cleveland Quarries, Ohio) serves as the canonical benchmark solid in physical acoustics studies of NRUS, DAET, and slow dynamics because its dynamic stress-strain response departs strongly from linear elasticity at strains above $\sim 10^{-6}$ \citep{WinklerNur,johnson1996resonance,Mavko2020}.
Petrographic and neutron-scattering observations show that Berea sandstone is a well-sorted, quartz-rich ($>90\%$) granular rock in which stiff crystalline quartz grains ($\sim 100\text{--}150~\mu\mathrm{m}$ in diameter) are bonded by compliant diagenetic silica overgrowths, minor clay, and trace carbonate cement \citep{zimmerman1990compressibility,darling2004neutron,Mavko2009}.
Following the \textit{bricks-and-mortar} paradigm \citep{guyer2009nonlinear,hill2025material}, we partition the micro-CT geometry into three distinct phases [Fig.~\ref{fig:4}(a),(b)]: (1) linearly elastic crystalline quartz grains (the ``bricks'', colored orange), (2) a compliant nonlinear intergranular diagenetic phase (the ``mortar'', colored blue), and (3) dry pore space (white).

The computational specimen has width $W \approx 700~\mu\mathrm{m}$ and length $L \approx 2800~\mu\mathrm{m}$ [Fig.~\ref{fig:4}(a)].
To evaluate this domain from the perspective of a Representative Elementary Volume (REV) and acoustic scaling, we compare the microstructural length scale $d$ (mean grain diameter $d \approx 100\text{--}150~\mu\mathrm{m}$) against both the sample dimensions and the resonant acoustic wavelength $\lambda$.
The domain spans approximately $20\text{--}28$ grains along its length $L$ and $5\text{--}7$ grains across its width $W$.
For the fundamental half-wavelength longitudinal bar mode ($\lambda = 2L = 5600~\mu\mathrm{m}$), the wavelength-to-grain ratio is $\lambda / d \approx 37\text{--}56 \gg 1$, ensuring that the standing acoustic wave samples the composite medium in the long-wavelength effective-continuum regime rather than the Rayleigh or Mie scattering regime.
At the same time, because the transverse cross-section contains only $5\text{--}7$ grains, the specimen acts as a mesoscopic quasi-REV: it is sufficiently large to support a well-defined longitudinal bar mode between sensors 1 and 2, yet sufficiently narrow to preserve realistic grain-scale force chains and localized stress focusing across the microstructure.

The crystalline quartz grains are governed by the standard isotropic linear elastic strain-energy density
\begin{equation}\label{eq:elasticE}
    {\cal E}_X = \frac{1}{2}\mathbb{C}_{ijkl}\varepsilon_{ij}\varepsilon_{kl},
\end{equation}
where $\mathbb{C}_{ijkl}$ is the isotropic fourth-order stiffness tensor parameterized by the grain Young's modulus $E$ and Poisson's ratio $\nu$.
In contrast, the compliant intergranular diagenetic phase is modeled via a sixth-order Landau-type volumetric strain-energy density modulated by the internal slow-dynamics conditioning variable $\gamma_{SD}(t)$ \citep{landau1937theory,hill2025material}:
\begin{equation}\label{eq:eta}
    {\cal E}_D(\eta; \gamma_{SD}) = \phi_6(\eta; \gamma_{SD}) = \frac{a\big(1-\gamma_{SD}(t)\big)}{2}\eta^2 - \frac{b}{4}\eta^4 + \frac{c}{6}\eta^6,
\end{equation}
where $\eta = J - 1 \approx \nabla\cdot \mathbf{u} = \varepsilon_{kk}$ is the local volumetric strain invariant ($J = \det\mathbf{F}$ being the determinant of the deformation gradient $\mathbf{F}$), and $a, b, c > 0$ are the quadratic, quartic, and sextic Landau elastic coefficients, respectively.
Differentiating $\mathcal{E}_D$ with respect to the strain tensor at fixed instantaneous state $\gamma_{SD}(t)$ yields the complete Cauchy stress tensor implemented for the intergranular phase:
\begin{equation}\label{eq:sigma_D}
    \sigma_{ij}^D = \frac{\partial {\cal E}_D}{\partial \eta}\delta_{ij} = \Big[a\big(1-\gamma_{SD}(t)\big)\eta - b\eta^3 + c\eta^5\Big]\delta_{ij}.
\end{equation}
As shown explicitly by Eq.~\eqref{eq:sigma_D}, the deviatoric (shear) stress components within the intergranular phase vanish ($\sigma_{ij}^{D,\mathrm{dev}} = 0$) in this reduced volumetric formulation.
This choice does not render the composite bar fluid-like: macroscopic shear and flexural stability are maintained by the contiguous, linearly elastic quartz grain skeleton [Eq.~\eqref{eq:elasticE}] and the tortuous, interlocking geometry of the grain boundaries [Fig.~\ref{fig:4}(a),(b)].
While natural rock contacts also exhibit shear nonlinearity and frictional sliding that could be represented by adding a deviatoric potential $W_{\mathrm{dev}}(\varepsilon_{ij}', \chi)$ (where $\varepsilon_{ij}' = \varepsilon_{ij} - \frac{1}{3}\eta\delta_{ij}$), isolating the volumetric Landau nonlinearity demonstrates that normal compliance modulation within intergranular interfaces is already sufficient to generate the primary macroscopic signatures of NRUS softening and recovery.

From an energetic perspective, for any bounded state variable $\gamma_{SD} \in [0, \gamma_{\max}]$ with $\gamma_{\max} < 1$, the strain-energy density $\mathcal{E}_D(\eta; \gamma_{SD})$ in Eq.~\eqref{eq:eta} is globally bounded from below ($\mathcal{E}_D \to +\infty$ as $|\eta| \to \infty$) because the positive sextic term $\frac{c}{6}\eta^6$ stabilizes the quartic softening term $-\frac{b}{4}\eta^4$.
The local tangent bulk modulus of the intergranular phase is
\begin{equation}\label{eq:K_tan}
    K_{\mathrm{tan}}(\eta; \gamma_{SD}) = \frac{\partial \sigma_{kk}^D / 3}{\partial \eta} = a\big(1-\gamma_{SD}(t)\big) - 3b\eta^2 + 5c\eta^4.
\end{equation}
The Landau coefficients $a = 0.08~\mathrm{GPa}$, $b = 1.28 \times 10^7~\mathrm{GPa}$, and $c = 5.6 \times 10^{14}~\mathrm{GPa}$ (Table~\ref{tab:1}) were calibrated in our prior quasistatic study \citep{hill2025material} so that $K_{\mathrm{tan}}$ exhibits a localized softening valley centered at volumetric strains $|\eta| = \sqrt{3b/(10c)} \approx 83~\mu\varepsilon$ [spanning $|\eta| \in [50, 150]~\mu\varepsilon$ in Fig.~\ref{fig:4}(c)] before steep sextic re-hardening dominates at $|\eta| \gtrsim 150~\mu\varepsilon$.
For the quartz grains, the Young's modulus $E = 97.8~\mathrm{GPa}$ and density $\rho_g = 2470~\mathrm{kg/m^3}$ reflect standard quartz mineral properties.
We note that crystalline $\alpha$-quartz possesses an anomalously low isotropic Poisson's ratio ($\nu_{\mathrm{VRH}} \approx 0.077$; \citealt{Mavko2020}); in our two-dimensional plane-strain simulations, the grain Poisson's ratio was set to $\nu = 0.007$ (Table~\ref{tab:1}).
Because the longitudinal bar resonance is governed by the plane-strain axial modulus $E/(1-\nu^2)$, using $\nu = 0.007$ in place of $\nu = 0.077$ changes $E/(1-\nu^2)$ by less than $0.5\%$ ($1.00005 E$ versus $1.0059 E$), which has a negligible effect on wave speeds and resonant frequencies.

The temporal evolution of the internal conditioning variable $\gamma_{SD}(t)$ in each intergranular finite element is governed by the rate equation implemented in our custom \textsc{HOSS} constitutive subroutine:
\begin{align} \label{eq:isoft}
    \frac{\partial \gamma_{SD}(t)}{\partial t} &= -\frac{\gamma_{SD}(t)}{\tau_{SD}} + s_{\mathrm{rate}}\left(\frac{(\eta/\varepsilon_0)^2}{1+(\eta/\varepsilon_0)^2}\right), \\
    0 &\le \gamma_{SD}(t) \le \gamma_{\max}. \label{eq:isoft_cap}
\end{align}
Here, $\tau_{SD} = 10^{-3}~\mathrm{s}$ ($1~\mathrm{ms}$) is the characteristic slow-dynamics relaxation time, $\varepsilon_0 = 10^{-6}$ is the local volumetric strain threshold for conditioning activation, $s_{\mathrm{rate}}$ is the conditioning rate coefficient, and $\gamma_{\max} = 0.02$ is an explicit saturation cap limiting the maximum conditioning-induced reduction of the quadratic modulus $a(1-\gamma_{SD})$ to $2\%$ [Fig.~\ref{fig:4}(c)].
In the normalized unit system employed by \textsc{HOSS} (where time is measured in nanoseconds, $1~\mathrm{ns} = 10^{-9}~\mathrm{s}$, and $\tau_{SD} = 10^6~\mathrm{ns}$), the input parameter is specified as $s = 2 \times 10^{-7}~\mathrm{ns}^{-1}$ ($s_{\mathrm{rate}} = 200~\mathrm{s}^{-1}$ in SI units; Table~\ref{tab:1}).
Writing Eq.~\eqref{eq:isoft} in standard relaxation-to-equilibrium form, $\dot{\gamma}_{SD} = -\tau_{SD}^{-1}[\gamma_{SD} - \gamma_{\mathrm{eq}}(\eta)]$, shows that the unclamped asymptotic equilibrium level is $\gamma_{\mathrm{eq,unclamped}}(\eta \gg \varepsilon_0) = s_{\mathrm{rate}}\tau_{SD} = (2 \times 10^{-7}~\mathrm{ns}^{-1})(10^6~\mathrm{ns}) = 0.20$, which is truncated at $\gamma_{\max} = 0.02$ by Eq.~\eqref{eq:isoft_cap} whenever sustained supra-threshold straining drives $\gamma_{SD}$ to the $2\%$ ceiling.
When the pump excitation is reduced to a weak probe ($\eta \ll \varepsilon_0$), the source term in Eq.~\eqref{eq:isoft} becomes negligible and $\gamma_{SD}(t)$ decays monotonically ($\dot{\gamma}_{SD} \approx -\gamma_{SD}/\tau_{SD} \le 0$) back toward its unconditioned equilibrium state $\gamma_{SD} = 0$.
While Section~2.1 demonstrated that an analytical superposition of relaxation modes $\gamma_{SD}(t) = \int_{\tau_{\varepsilon_{\min}}}^{\tau_{\varepsilon_{\max}}} \rho(\tau)\gamma(\tau,t)\,d\tau$ with $\rho(\tau) = C/\tau$ is required to generate exact $\log(t)$ recovery across multiple decades of time, the two-dimensional dynamic FEM simulations employ a single relaxation time $\tau_{SD} = 10^{-3}~\mathrm{s}$ per element.
This single-relaxation-time implementation avoids storing an array of internal state variables at every Gauss point while cleanly demonstrating the two-order-of-magnitude timescale separation between fast mechanical damping ($\tau = 10^{-5}~\mathrm{s}$) and slow internal conditioning ($\tau_{SD} = 10^{-3}~\mathrm{s}$).

Thin elastic buffer strips with the same properties as the quartz grains are bonded to the left ($x = -L/2$) and right ($x = +L/2$) ends of the micro-CT domain to transmit uniform axial tractions without local boundary-edge singularities.
Symmetric, opposing harmonic normal tractions are prescribed on the two end faces $\Gamma_L = \{x=-L/2\}$ and $\Gamma_R = \{x=+L/2\}$:
\begin{align}
    \sigma_{ij} n_j &= t_i \qquad \text{on} \qquad \partial\Omega_t = \Gamma_L \cup \Gamma_R, \\
    t_i(\mathbf{x},t) &=
    \begin{cases}
        A\sin(\omega t)\,\delta_{i1}, & \mathbf{x}\in\Gamma_L, \\[4pt]
        -A\sin(\omega t)\,\delta_{i1}, & \mathbf{x}\in\Gamma_R,
    \end{cases}
\end{align}
where $n_j$ is the outward unit normal, $\delta_{i1}$ is the Kronecker delta selecting the axial ($x$) direction, $\omega$ is the angular driving frequency, and $A$ is the normalized traction amplitude ($A = 1$ corresponds to $100~\mathrm{Pa}$ axial stress; Table~\ref{tab:1}).

Because the porous microstructure is heterogeneous, point strains fluctuate strongly from grain to grain and modal nodes do not lie strictly at the geometric center $x = 0$.
To measure the macroscopic axial response, a virtual long-gauge extensometer is defined between sensor 1 ($x_1$) and sensor 2 ($x_2$) spanning the bulk of the bar [Fig.~\ref{fig:4}(a)], yielding the bulk strain $E_{12}(t) = [u_1(x_2,t)-u_1(x_1,t)]/(x_2-x_1)$.
Once initial ring-up transients have decayed ($t > t_0$), the steady-state strain waveform is projected onto in-phase and quadrature sinusoidal basis functions at the drive frequency $\omega_i$ over an integer-cycle integration window $\Delta t$ (lock-in detection):
\begin{align}
    a_i &= \frac{1}{\Delta t} \int_{t_0}^{t_0+\Delta t} \sin(\omega_i t) E_{12}(t)\, dt, \label{eq:lockin_a} \\
    b_i &= \frac{1}{\Delta t} \int_{t_0}^{t_0+\Delta t} \cos(\omega_i t) E_{12}(t)\, dt, \label{eq:lockin_b} \\
    R_i &= \sqrt{a_i^2+b_i^2} \quad \forall \omega_i. \label{eq:res}
\end{align}

The Rayleigh mass-damping timescale is set to $(\beta/\bar{\rho})^{-1} = \tau = 10^{-5}~\mathrm{s}$ ($10~\mu\mathrm{s}$), yielding an effective quality factor $Q \approx \omega_{\mathrm{res}}\tau / 2 \approx 25\text{--}30$ that allows each discrete $(A,\omega)$ simulation to ring up to steady state within $\sim 100~\mu\mathrm{s}$.
Crucially, this damping time satisfies $\tau_{SD} / \tau = 10^2 \gg 1$, ensuring that mechanical ring-down ceases in $t_{\mathrm{ringdown}} \approx 3\tau = 30~\mu\mathrm{s}$ while internal state recovery proceeds over several milliseconds (verified analytically and numerically in Appendix~\ref{appendix:c} and Supplementary Figure~S1).
All simulation parameters are summarized in Table~\ref{tab:1}.

\begin{table}[ht]
    \caption{\label{tab:1}Material and numerical parameters used in the two-dimensional \textsc{HOSS} finite element simulations.}
    \begin{ruledtabular}
    \begin{tabular}{llcc}
        Phase / Category & Parameter & Symbol & Value and Unit \\ \hline
        Crystalline Grains & Young's modulus & $E$ & $97.8~\mathrm{GPa}$ \\
        & Poisson's ratio & $\nu$ & $0.007$ \\
        & Mass density & $\rho_g$ & $2470~\mathrm{kg/m^3}$ \\ \hline
        Intergranular Phase & Mass density & $\rho_d$ & $1000~\mathrm{kg/m^3}$ \\
        & Quadratic Landau coefficient & $a$ & $0.08~\mathrm{GPa}$ \\
        & Quartic Landau coefficient & $b$ & $1.28 \times 10^{7}~\mathrm{GPa}$ \\
        & Sextic Landau coefficient & $c$ & $5.6 \times 10^{14}~\mathrm{GPa}$ \\
        & Slow-dynamics relaxation time & $\tau_{SD}$ & $1 \times 10^{-3}~\mathrm{s}$ ($10^6~\mathrm{ns}$) \\
        & Conditioning rate parameter & $s_{\mathrm{rate}}$ ($s$) & $200~\mathrm{s}^{-1}$ ($2 \times 10^{-7}~\mathrm{ns}^{-1}$) \\
        & Maximum softening cap & $\gamma_{\max}$ & $0.02$ ($2\%$) \\
        & Characteristic strain threshold & $\varepsilon_0$ & $1 \times 10^{-6}$ \\ \hline
        System / Loading & Rayleigh mass-damping time & $\tau = (\beta/\bar{\rho})^{-1}$ & $1 \times 10^{-5}~\mathrm{s}$ \\
        & Reference traction scale ($A=1$) & $t_0$ & $100~\mathrm{Pa}$ \\
    \end{tabular}
    \end{ruledtabular}
\end{table}

\section{Results}
\begin{figure}[ht]
    \centering
    \includegraphics[width=0.98\linewidth]{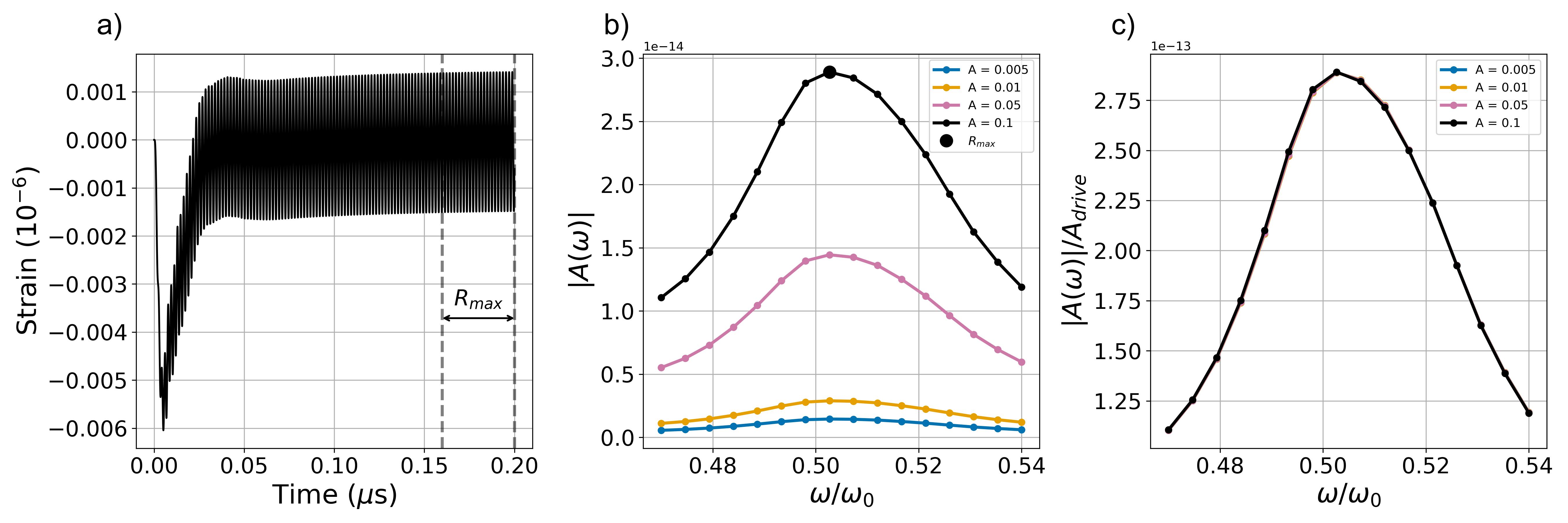}
    \caption{Linear regime strain response and resonance curves. (a) Macroscopic bulk strain $E_{12}(t)$ measured between sensors 1 and 2 [Fig.~\ref{fig:4}(a)] during ring-up to steady state; lock-in amplitude $R_i$ is extracted within the steady-state window marked by vertical dashed lines. (b) Resonance curves $R_i(\omega/\omega_0)$ for progressively increasing, sub-threshold drive amplitudes ($A = 0.005$ to $0.1$). Each point represents an independent dynamic FEM simulation. (c) Resonance curves from (b) normalized by the drive amplitude $A_{\mathrm{drive}}$, collapsing onto a single curve and confirming strictly linear elastic behavior.}
    \label{fig:5}
\end{figure}

Following laboratory NRUS protocol, we first sweep across driving frequencies at low excitation amplitudes ($A \in [0.005, 0.1]$, corresponding to $0.5\text{--}10~\mathrm{Pa}$) to identify the fundamental linear longitudinal resonance of the heterogeneous bar.
For a homogeneous elastic rod of length $L$ and wave speed $c_0 = \sqrt{E/\rho_g}$, the undamped fundamental frequency is $f_{\mathrm{hom}} = c_0 / (2L)$ ($\omega_0 = 2\pi f_{\mathrm{hom}}$).
Because the compliant intergranular network and pore space reduce the effective composite stiffness relative to pure quartz, the fundamental resonance of the Berea sandstone mesh occurs at normalized angular frequency $\omega/\omega_0 \approx 0.502$ [Fig.~\ref{fig:5}(b)].
Figure~\ref{fig:5}(a) shows the bulk strain time series $E_{12}(t)$ ringing up to harmonic steady state within $\sim 0.15~\mathrm{ms}$.
At these weak probe amplitudes, local intergranular strains remain well below $\varepsilon_0 = 10^{-6}$, leaving $\gamma_{SD} \approx 0$.
Consequently, the resonance peaks do not shift in frequency [Fig.~\ref{fig:5}(b)], and normalizing the response curves by the drive amplitude $A_{\mathrm{drive}}$ collapses all curves onto a single symmetric Lorentzian profile [Fig.~\ref{fig:5}(c)], consistent with the linear fast-dynamics regime [Fig.~\ref{fig:2}(a)].
These low-drive sweeps also serve as a fixed-state control ($\gamma_{SD} \approx 0$), confirming that the numerical solver and Rayleigh mass damping introduce no artificial frequency drift when internal conditioning is inactive.

\begin{figure}[ht]
    \centering
    \includegraphics[width=0.98\linewidth]{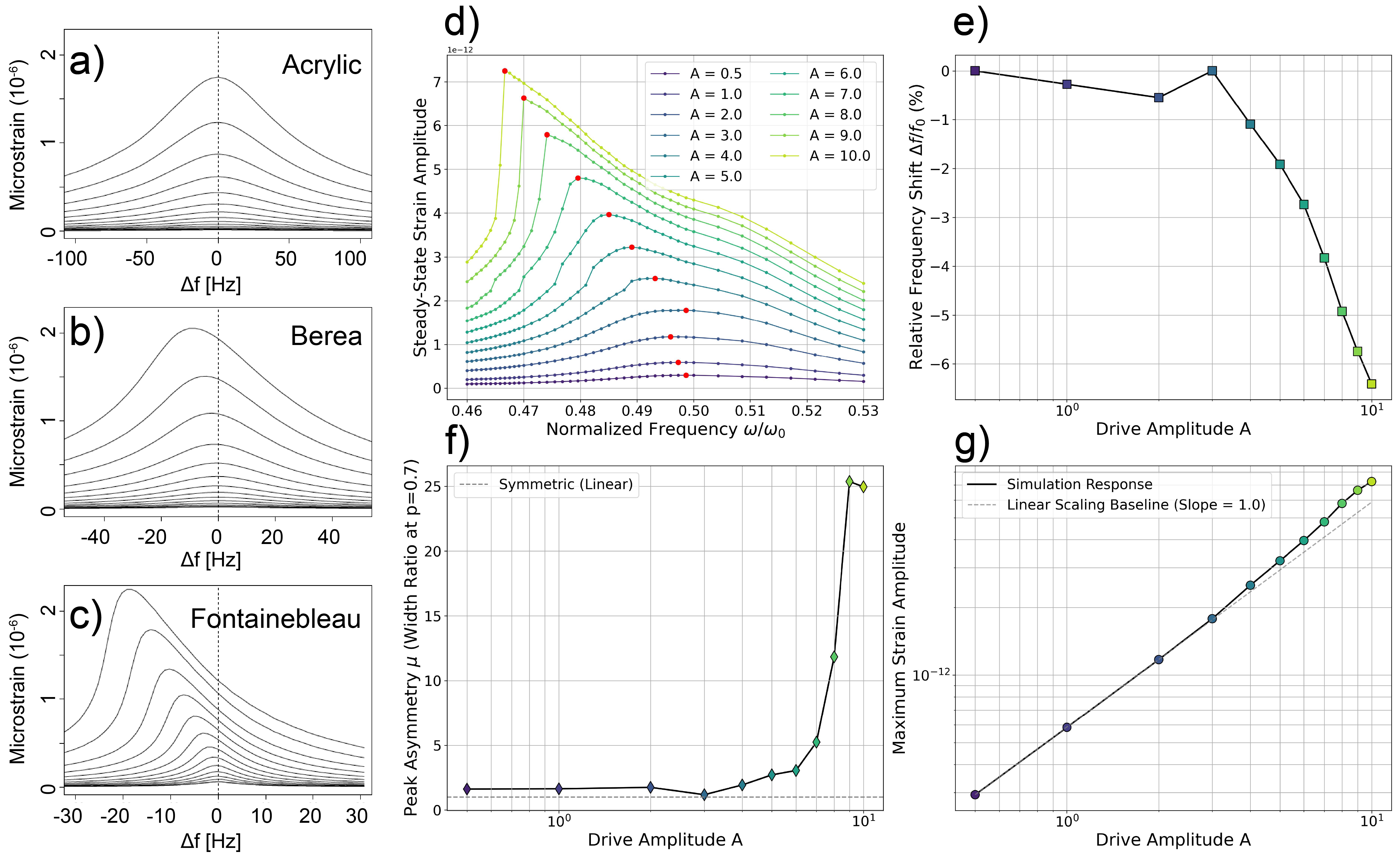}
    \caption{Comparison of laboratory NRUS measurements and two-dimensional numerical simulations. (a)--(c) Experimental resonance curves for (a) linear elastic acrylic, (b) Berea sandstone, and (c) Fontainebleau sandstone [reproduced from \citet{Pasqualini2007}, Fig.~1]. (d) Simulated steady-state resonance curves compiled from $462$ discrete $(A,\omega)$ \textsc{HOSS} simulations across drive amplitudes $A = 0.5$ to $10.0$; red dots mark the resonance peaks. (e) Fractional resonance frequency shift $\Delta f/f_0$ (\%) versus drive amplitude $A$. (f) Peak asymmetry ratio $\mu_{\mathrm{asym}}$ (right-to-left half-width ratio at $70\%$ peak height) versus drive amplitude $A$, quantifying leftward peak bending above the symmetric linear baseline (dashed line). (g) Maximum steady-state strain amplitude versus drive amplitude $A$ on logarithmic axes compared against a linear scaling baseline (dashed line, slope $= 1.0$), showing nonlinear departure above $A \approx 3$.}
    \label{fig:6}
\end{figure}

To investigate nonlinear fast dynamics and conditioning, we execute a high-resolution grid of $462$ independent \textsc{HOSS} simulations spanning $11$ drive amplitudes ($A = 0.5$ to $10.0$, corresponding to $50\text{--}1000~\mathrm{Pa}$) and $42$ normalized frequencies ($\omega/\omega_0 = 0.460$ to $0.530$).
Figure~\ref{fig:6} compares published laboratory NRUS measurements for linear acrylic, Berea sandstone, and Fontainebleau sandstone \citep[Figs.~\ref{fig:6}(a)--\ref{fig:6}(c), reproduced from][]{Pasqualini2007} against our two-dimensional microstructure-informed simulations [Figs.~\ref{fig:6}(d)--\ref{fig:6}(g)].
From each simulated resonance curve in Fig.~\ref{fig:6}(d), we extract three quantitative physical-acoustics metrics:
\begin{enumerate}
    \item \textbf{Fractional Resonance Frequency Shift} [Fig.~\ref{fig:6}(e)]:
    \begin{equation}
        \frac{\Delta f}{f_0} = \frac{f_{\mathrm{peak}}(A) - f_0}{f_0},
    \end{equation}
    where $f_0$ is the linear resonance frequency at $A = 0.5$.
    \item \textbf{Peak Asymmetry Ratio} [Fig.~\ref{fig:6}(f)]:
    \begin{equation}
        \mu_{\mathrm{asym}} = \frac{\omega_{\mathrm{right}} - \omega_{\mathrm{peak}}}{\omega_{\mathrm{peak}} - \omega_{\mathrm{left}}},
    \end{equation}
    evaluated at $70\%$ of the peak maximum ($p = 0.7$), where $\mu_{\mathrm{asym}} = 1.0$ corresponds to a symmetric linear resonance curve and $\mu_{\mathrm{asym}} > 1.0$ quantifies leftward Duffing-like peak bending.
    \item \textbf{Peak Amplitude Scaling} [Fig.~\ref{fig:6}(g)]: Maximum steady-state strain response $R_{\max}(A)$ plotted against drive amplitude $A$ relative to a linear scaling baseline of slope $1.0$.
\end{enumerate}

As shown in Figs.~\ref{fig:6}(d)--\ref{fig:6}(g), the simulated response remains nearly linear up to $A \approx 2\text{--}3$ ($|\Delta f/f_0| < 0.5\%$, $\mu_{\mathrm{asym}} \approx 1.2\text{--}1.7$, and $R_{\max} \propto A$).
Above the macroscopic transition amplitude $A \approx 3$ (where local intergranular strains $\eta$ enter the $50\text{--}120~\mu\varepsilon$ softening valley and exceed $\varepsilon_0 = 10^{-6}$), the resonance peak shifts monotonically downward, reaching $\Delta f / f_0 = -6.4\%$ at $A = 10.0$ [Fig.~\ref{fig:6}(e)].
Simultaneously, the resonance curves develop pronounced leftward peak bending, with $\mu_{\mathrm{asym}}$ rising sharply to $\sim 25$ at $A = 9\text{--}10$ [Fig.~\ref{fig:6}(f)], and $R_{\max}(A)$ departs superlinearly above the slope-1.0 baseline [Fig.~\ref{fig:6}(g)] due to modulus softening.
These simulated behaviors closely mirror the experimental progression from linear acrylic [Fig.~\ref{fig:6}(a)] to Berea and Fontainebleau sandstones [Figs.~\ref{fig:6}(b) and \ref{fig:6}(c)], where laboratory NRUS sweeps exhibit $\Delta f / f_0$ shifts of $-1\%$ to $-5\%$ and strong leftward asymmetry across microstrain excitation levels \citep{Pasqualini2007,ten1996slow,Riviere_JGR_2015}.
We emphasize that because the constitutive parameters in Table~\ref{tab:1} were fixed \textit{a priori} rather than fitted via inverse optimization to the curves in Fig.~\ref{fig:6}(b), this comparison represents a forward mechanistic validation of the two-phase continuum framework rather than a specimen-specific calibration.
At extreme drive levels ($A > 20.0$, corresponding to $>2000~\mathrm{Pa}$; Supplementary Figure~S2), local intergranular strains exceed $|\eta| \approx 150~\mu\varepsilon$ and enter the steep sextic re-hardening branch of Eq.~\eqref{eq:eta} [Fig.~\ref{fig:4}(c)], a regime that in real rock corresponds to irreversible microfracturing beyond the scope of nondestructive NRUS testing.

\begin{figure}[ht]
    \centering
    \includegraphics[width=0.98\linewidth]{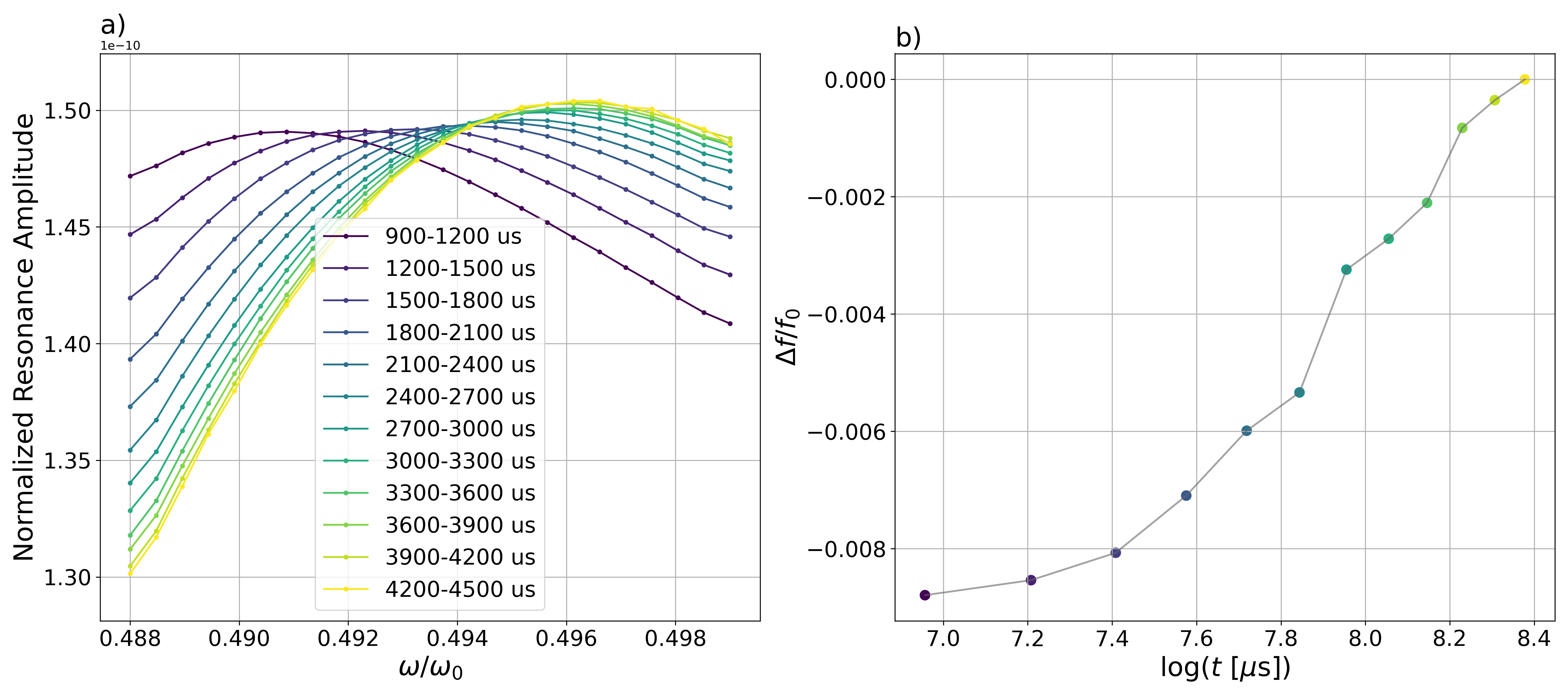}
    \caption{Simulated pump-probe slow-dynamics recovery sweep. (a) Probe resonance curves ($A=0.2$) normalized by drive amplitude across successive $300~\mu\mathrm{s}$ windows following termination of the conditioning pump ($A=10.0$) at $t = 400~\mu\mathrm{s}$. Curves are color-coded by window center time from $900\text{--}1200~\mu\mathrm{s}$ (dark purple) to $4200\text{--}4500~\mu\mathrm{s}$ (yellow); the $400\text{--}900~\mu\mathrm{s}$ interval is excluded to eliminate transient mechanical ring-down. (b) Fractional resonance frequency shift $\Delta f/f_0$ versus natural logarithm of elapsed window center time $\log(t~[\mu\mathrm{s}])$, showing recovery toward the unconditioned reference state over $t \sim 0.9\tau_{SD}$ to $4.5\tau_{SD}$.}
    \label{fig:7}
\end{figure}

To examine slow-dynamics recovery, we simulate a pump-probe protocol in which the bar is first conditioned at high pump amplitude ($A = 10.0$) for $400~\mu\mathrm{s}$ to establish a softened NESS, after which the excitation is abruptly stepped down at $t_{\mathrm{switch}} = 400~\mu\mathrm{s}$ to a weak probe amplitude ($A = 0.2$) and tracked up to $t = 5000~\mu\mathrm{s}$ ($5~\mathrm{ms}$).
The time resolved resonance curves are extracted across $12$ successive, non-overlapping $300~\mu\mathrm{s}$ lock-in windows spanning $t \in [900, 4500]~\mu\mathrm{s}$ (omitting the $400\text{--}900~\mu\mathrm{s}$ interval immediately after the switch so that mechanical ring-down, $t_{\mathrm{ringdown}} \approx 30\text{--}100~\mu\mathrm{s}$, has completely decayed; see Appendix~\ref{appendix:c}).
As elapsed recovery time increases, the normalized probe resonance peak systematically migrates from $\omega/\omega_0 \approx 0.491$ (dark purple, $900\text{--}1200~\mu\mathrm{s}$) back toward the unconditioned linear resonance at $\omega/\omega_0 \approx 0.496$ (yellow, $4200\text{--}4500~\mu\mathrm{s}$) [Fig.~\ref{fig:7}(a)], corresponding to a fractional frequency recovery of $\Delta f / f_0 \approx +0.9\%$ [Fig.~\ref{fig:7}(b)].

Plotting $\Delta f / f_0$ against the natural logarithm of elapsed window-center time, $\ln(t~[\mu\mathrm{s}])$ [Fig.~\ref{fig:7}(b)], shows an approximately linear recovery trend over the observation interval $t \in [900,4500]~\mu\mathrm{s}$ ($\ln t \in [6.96, 8.38]$).
Because the 2D FEM implementation employs a single characteristic relaxation time $\tau_{SD} = 1000~\mu\mathrm{s}$ [Eq.~\eqref{eq:isoft}] and the pump is stepped down at $t_{\mathrm{switch}} = 400~\mu\mathrm{s}$, this interval spans elapsed recovery times from $\Delta t \approx 0.65\tau_{SD}$ ($t = 1050~\mu\mathrm{s}$) to $\Delta t \approx 3.95\tau_{SD}$ ($t = 4350~\mu\mathrm{s}$), capturing the active relaxation regime over which $\sim 95\text{--}98\%$ of the modulus recovery occurs.
Within this active transition window ($\Delta t \lesssim 4\tau_{SD}$), the exponential relaxation trajectory varies approximately linearly with $\ln(t)$, whereas at longer times ($\Delta t \gg 4\tau_{SD}$) a single-$\tau_{SD}$ response plateaus at full recovery ($\Delta f/f_0 \to 0$), analogous to the upper cutoff $t > \tau_{\varepsilon_{\max}}$ in Fig.~\ref{fig:1}(b). Sustaining logarithmic recovery across multiple decades of time therefore requires replacing the single $\tau_{SD}$ with the log-uniform relaxation spectrum of Section~2.1.

\section{Discussion}
The microstructure-informed continuum framework developed here offers several advantages for physical acoustics modeling of nonlinear mesoscopic elasticity and slow dynamics.
By confining the nonlinear Landau potential and internal state variable to the compliant intergranular phase while treating the crystalline grains as linearly elastic, the model honors experimental neutron-diffraction evidence that macroscopic nonlinearity in sandstones originates at grain boundaries \citep{darling2004neutron,hill2025material}.
Previous theoretical models have successfully represented slow dynamics using homogenized distributions of non-equilibrium strain components \citep{zeman2025distribution}, bond breaking and healing kinetics \citep{YORITOMO2025}, frictionally aging contacts \citep{Sens-Schonffelder}, thermally activated defect potentials \citep{Lebedev_AP_2014,Aleshin2005,Aleshin2007,Aleshin2009}, soft-ratchet contact mechanics \citep{Vakhnenko2004,Vakhnenko2008}, and the Local Interaction Simulation Approach (LISA) \citep{Scalerandi2003LISA,DelsantoScalerandi2003,Delsanto2005Mesoscopic}.
Rather than competing with the rich contact-level phenomenology of those formulations, the present model embeds an internal conditioning state directly within an explicitly resolved micro-CT grain architecture.
As a result, spatial stress focusing, force-chain partitioning, and localized conditioning emerge from the heterogeneous microstructure while remaining compatible with standard explicit finite element solvers across both quasistatic and dynamic loading regimes.

Resolving the micro-CT geometry also reveals strong spatial heterogeneity in the local acoustic response.
Extracting point-velocity resonance spectra at each of the six individual sensor locations [Fig.~\ref{fig:4}(a); Supplementary Figure~S3] demonstrates that the macroscopic resonance curve is dominated by load-bearing force chains near the driven boundaries (e.g., sensor 1), whereas interior sensors off the primary stress pathways (sensors 4, 5, and 6) experience substantially lower local strain amplitudes.
In laboratory resonant-bar experiments, transducers or laser vibrometers measure the spatially integrated bulk response, smoothing out these grain-scale fluctuations; however, photoelasticity experiments \citep{Brunet2008GRL} and granular dynamics simulations \citep{Gao2019StressChains} confirm that internal acoustic stress fields are highly filamentary.
Because local conditioning in Eq.~\eqref{eq:isoft} scales nonlinearly with $(\eta/\varepsilon_0)^2$, stress focusing along primary grain bridges disproportionately controls the macroscopic onset of softening.

Several limitations of the current proof-of-concept implementation warrant discussion and motivate future work:
\begin{enumerate}
    \item \textbf{Damping and Multi-Decade Relaxation Spectrum}: To maintain reasonable runtimes across hundreds of explicit FEM simulations, the Rayleigh mass damping was set to $\tau = 10~\mu\mathrm{s}$ ($Q \approx 25\text{--}30$) and a single relaxation time $\tau_{SD} = 1~\mathrm{ms}$ was used. Extending the framework to laboratory scale quality factors ($Q > 100$) and multi-decade $\log(t)$ recovery requires reducing $\beta$ and replacing the single state
  variable $\gamma_{SD}$ with an ensemble of $N$ internal variables, $\gamma_{SD}(t)
  = \frac{1}{N}\sum_{i=1}^N \gamma_{SD,i}(t)$, whose relaxation times $\tau_i$ are
  distributed log-uniformly according to $\rho(\tau) = C/\tau$ across
  $[\tau_{\varepsilon_{\min}}, \tau_{\varepsilon_{\max}}]$ as formulated in
  Section~2.1.
    \item \textbf{Deviatoric Nonlinearity and Hysteretic Attenuation}: The intergranular potential in Eq.~\eqref{eq:eta} includes only volumetric deformation $\eta = \varepsilon_{kk}$ and elastic modulus conditioning. Incorporating deviatoric strain invariants and cohesive-zone frictional slip will extend the framework to shear dominated deforamtion of torsional and flexural NRUS modes. There is also the potential for state depending viscous damping ($\sigma^{diss}\propto \gamma_{SD}\dot{\varepsilon}_{ij}$) for amplitude dependent attenuation effects ($\Delta Q^-1(A,t)$). 
    \item \textbf{Two-Dimensional Plane-Strain Geometry}: In a three-dimensional porous rock, the grain coordination number and pore connectivity are substantially higher than in a 2D section, and out-of-plane stress redistribution moderates local stress concentrations. Extending the \textsc{Grain2Mesh}--\textsc{HOSS} workflow to 3D micro-CT volumes is therefore essential before attempting quantitative specimen-by-specimen parameter inversion.
\end{enumerate}

Beyond laboratory resonant ultrasound and ultrasonic nondestructive evaluation (NDE) of microcracked engineering materials, this mesoscopic framework has broader relevance to rock physics and geophysical wave propagation.
In both active-source acousto-elastic monitoring and field-scale seismology, strong dynamic strain perturbations are observed to transiently reduce wave speeds followed by gradual logarithmic recovery \citep[e.g.,][]{Field1997,Beresnev2005,Savage2008,Brenguier2014,RONG201699,ZHAO2024}.
While extrapolating from a dry, unconfined 2D mesoscale domain to fluid-saturated, pressurized geological formations requires rigorous upscaling and poroelastic coupling, our results demonstrate how localized conditioning within compliant intergranular interfaces can govern macroscopic wave-speed reductions and recovery without requiring macroscopic fracture growth.

\section{Conclusion}
A microstructure-informed continuum finite element model is developed to simulate dynamic nonlinear mesoscopic elasticity and slow recovery in heterogeneous granular rock.
By localizing a sixth-order volumetric Landau strain-energy potential and a rate-dependent internal conditioning variable $\gamma_{SD}(t)$ to the compliant intergranular phase of a Berea sandstone micro-CT mesh, the model captures the transition from linear fast dynamics to amplitude-dependent resonance softening ($\Delta f/f_0$ up to $-6.4\%$), leftward peak asymmetry, non-equilibrium steady-state conditioning, and post-pump frequency recovery on a distinct slow dynamic relaxation timescale $\tau_{SD} \gg \tau$.
The explicit separation between rapid mechanical equilibration and slower internal state evolution provides a computationally tractable physical-acoustics bridge between grain-scale contact architecture and macroscopic resonant ultrasound observables.

\begin{acknowledgments}
This research benefited from discussions with E. Rougier and B. Euser to improve the implementation of the numerical modeling. This material is based upon work supported by the U.S. Department of Energy, Office of Science, Office of Basic Energy Sciences, Geosciences program under Award No. LANLE3CB. This research used resources provided by the Los Alamos National Laboratory Institutional Computing Program, which is supported by the U.S. Department of Energy National Nuclear Security Administration under Contract No. 89233218CNA000001. This work is dedicated to our colleague Robert A. Guyer. Approved for unlimited release LA-UR-26-22084.
\end{acknowledgments}

\section*{Author Declarations}
\subsection*{Conflict of Interest}
The authors declare no conflicts of interest relevant to this study.

\section*{Data Availability}
The data, simulation input files, and figure generation scripts that support the findings of this study are openly available in Zenodo at \citet{HillZenodoDynamic}.

\appendix
\section{Derivation of the Effective Complex Compliance}\label{appendix:a}
We start from the relaxation equation for a single mesoscopic element with relaxation time $\tau_{\varepsilon_i}$,
\begin{equation}
    \frac{d\varepsilon_i}{dt} 
    = -\frac{1}{\tau_{\varepsilon_i}}\left(\varepsilon_i - \frac{\sigma}{M}\right),
    \label{eq:single_element_ode}
\end{equation}
subject to a sinusoidal stress
\begin{equation}
    \sigma(t) = \sigma_0 \sin(\omega t).
\end{equation}
In steady state, after transients have decayed, the strain of element $i$ can be written as
\begin{equation}
    \varepsilon_i(t) = a_i \sin(\omega t) + b_i \cos(\omega t),
\end{equation}
with coefficients
\begin{align}
    a_i &= \frac{1}{1+(\omega \tau_{\varepsilon_i})^2} \frac{\sigma_0}{M}, \\
    b_i &= \frac{-\omega \tau_{\varepsilon_i}}{1+(\omega \tau_{\varepsilon_i})^2} \frac{\sigma_0}{M}.
\end{align}
The applied stress is written in complex form as
\begin{equation}
    \sigma(t) = \sigma_0 \sin(\omega t)
    = \Re\big[\hat{\sigma} e^{i\omega t}\big], 
    \qquad \hat{\sigma} = \sigma_0.
\end{equation}
We represent the strain in complex form as
\begin{equation}
    \varepsilon_i(t) = \Re\big[\hat{\varepsilon}_i e^{i\omega t}\big],
\end{equation}
and choose
\begin{equation}
    \hat{\varepsilon}_i = b_i + i a_i,
\end{equation}
so that
\begin{equation}
    \Re\big[\hat{\varepsilon}_i e^{i\omega t}\big]
    = b_i \cos(\omega t) + a_i \sin(\omega t),
\end{equation}
which reproduces the real strain $\varepsilon_i(t)$.

By definition, the complex compliance of element $i$ is
\begin{equation}
    J^*(\omega,\tau_{\varepsilon_i}) = \frac{\hat{\varepsilon}_i}{\hat{\sigma}} = \frac{b_i + i a_i}{\sigma_0}.
\end{equation}
Substituting the explicit expressions for $a_i$ and $b_i$ gives
\begin{align}
    b_i + i a_i
    &= \frac{\sigma_0}{M} \frac{-\omega \tau_{\varepsilon_i}}{1+(\omega\tau_{\varepsilon_i})^2}
       + i \frac{\sigma_0}{M} \frac{1}{1+(\omega\tau_{\varepsilon_i})^2} \\
    &= \frac{\sigma_0}{M} \frac{-\omega \tau_{\varepsilon_i} + i}{1+(\omega\tau_{\varepsilon_i})^2}.
\end{align}
Therefore,
\begin{equation}
    J^*(\omega,\tau_{\varepsilon_i})
    = \frac{1}{M} \frac{-\omega \tau_{\varepsilon_i} + i}{1+(\omega\tau_{\varepsilon_i})^2}.
\end{equation}
up to the usual choice of phase convention, thus:
\begin{equation}
    J^*(\omega,\tau_{\varepsilon_i})
    = \frac{1}{M} \frac{1 - i\omega\tau_{\varepsilon_i}}{1 + (\omega\tau_{\varepsilon_i})^2}
    = \frac{1}{M} \frac{1}{1 + i\omega\tau_{\varepsilon_i}}.
\end{equation}

\section{Connection Between Continuum Material Nonlinearity and Lumped-Element Dynamics}\label{appendix:b}
Here we summarize the mathematical connection between a nonlinear elastic constitutive model defined at the continuum level and the reduced lumped-element equation of motion employed in Section~2.2.

\subsection{Continuum Description of a Nonlinear Elastic Bar}
Consider a slender one-dimensional elastic bar of length $L$ with axial displacement field $u(x,t)$, where $x \in [-L/2, L/2]$. The axial strain is defined as
\begin{equation}
\varepsilon(x,t) = \frac{\partial u}{\partial x}.
\end{equation}
We assume a hyperelastic constitutive law derived from a sixth-order Landau strain-energy density,
\begin{equation}
\phi_6(\varepsilon)
=
\frac{a}{2}\varepsilon^2
-\frac{b}{4}\varepsilon^4
+\frac{c}{6}\varepsilon^6,
\qquad a,b,c>0.
\end{equation}
The corresponding axial stress follows from energetic conjugacy:
\begin{equation}
\Sigma(\varepsilon)
=
\frac{\partial \phi_6}{\partial \varepsilon}
=
a \varepsilon
-
b \varepsilon^3
+
c \varepsilon^5.
\end{equation}
The equation of motion for longitudinal vibration of the bar, including linear mass damping and external forcing, is given by
\begin{equation}
\rho \ddot{u}
+
\rho\frac{1}{\tau}\dot{u}
=
\frac{\partial \Sigma}{\partial x}
+
s(x,t),
\end{equation}
where $\rho$ is the mass density and $s(x,t)$ represents external body forces or boundary tractions.
Substituting the constitutive law yields the nonlinear wave equation
\begin{equation}
\rho \ddot{u}
+
\rho\frac{1}{\tau}\dot{u}
=
\frac{\partial}{\partial x}
\left[
a u_x
-
b (u_x)^3
+
c (u_x)^5
\right]
+
s(x,t).
\end{equation}

\subsection{Single-Mode (Galerkin) Reduction}
To obtain a reduced-order description appropriate for fundamental resonant dynamics, we project the displacement field onto a single dominant longitudinal mode,
\begin{equation}
u(x,t) \approx q(t) \psi(x),
\end{equation}
where $\psi(x)$ is the fundamental linear mode shape satisfying the boundary conditions of the bar and $q(t)$ is the generalized modal coordinate, giving strain $\varepsilon(x,t) \approx q(t)\psi'(x)$.
Substituting this ansatz into the equation of motion, multiplying by $\psi(x)$, and integrating over $x \in [-L/2, L/2]$ yields the modal equation
\begin{equation}
m_{\mathrm{eff}} \ddot{q}
+
\frac{m_{\mathrm{eff}}}{\tau}\dot{q}
+
k_2 q
-
k_4 q^3
+
k_6 q^5
=
Q(t),
\end{equation}
where the effective modal mass, stiffness coefficients, and generalized forcing are defined as
\begin{align}
m_{\mathrm{eff}} &= \int_{-L/2}^{L/2} \rho \psi^2(x) dx, \\
k_2 &= a \int_{-L/2}^{L/2} [\psi'(x)]^2 dx, \\
k_4 &= b \int_{-L/2}^{L/2} [\psi'(x)]^4 dx, \\
k_6 &= c \int_{-L/2}^{L/2} [\psi'(x)]^6 dx, \\
Q(t) &= \int_{-L/2}^{L/2} s(x,t) \psi(x) dx.
\end{align}

\subsection{Lumped-Element Equation of Motion}
Dividing the modal equation by $m_{\mathrm{eff}}$ and identifying the generalized coordinate $u(t) \equiv q(t)$ yields the lumped-element model used in Section~2.2 [Eq.~\eqref{eq:lumped}]:
\begin{equation}
\ddot{u}
+
\frac{1}{\tau}\dot{u}
=
-\omega_0^2
\Big[
(1+\gamma_{SD}(t)) a u
-
b u^3
+
c u^5
\Big]
+
F_P(t)
+
F_p(t),
\end{equation}
where the effective modal parameters are defined (up to normalization) by
\begin{equation}
\omega_0^2 a = \frac{k_2}{m_{\mathrm{eff}}},
\qquad
\omega_0^2 b = \frac{k_4}{m_{\mathrm{eff}}},
\qquad
\omega_0^2 c = \frac{k_6}{m_{\mathrm{eff}}}.
\end{equation}
Time-dependent stiffness modulation $\gamma_{SD}(t)$ corresponds to a slow temporal variation of the quadratic Landau coefficient $a \to a(t) = a_0[1+\gamma_{SD}(t)]$:
\begin{equation}
    k_2(t) = a(t) \int_{-L/2}^{L/2}[\psi'(x)]^2 dx \quad \Rightarrow \quad \frac{k_2(t)}{m_{\mathrm{eff}}}=\omega_0^2a[1+\gamma_{SD}(t)].
\end{equation}

\section{Separation of Numerical Mass Damping and Internal State Recovery}\label{appendix:c}
To verify that the simulated slow-dynamics recovery in Fig.~\ref{fig:7} is governed by the internal state variable $\gamma_{SD}(t)$ rather than an artifact of numerical Rayleigh mass damping (mechanical ring-down), we analyze the characteristic timescales of the coupled system using a one-dimensional discretized bar model that shares the exact mesoscopic material parameters, length ($L = 2.8~\mathrm{mm}$), and damping timescale ($t_0 \equiv \tau = 10~\mu\mathrm{s}$) of the two-dimensional \textsc{HOSS} simulations (Supplementary Figure~S1a).
In this explicit finite-difference chain, the equation of motion for node $i$ of mass $m$ driven by the spatial stress gradient across cross-sectional area $A_c$ is
\begin{equation}
m \ddot{u}_i(t) + \frac{m}{t_0} \dot{u}_i(t) - A_c \left[ \sigma_{i+1/2}(t) - \sigma_{i-1/2}(t) \right] = F_{\mathrm{ext},i}(t),
\label{eq:motion_damping_app}
\end{equation}
where the stress in the nonlinear intergranular spring elements incorporates both conditioning softening and Landau anharmonicity:
\begin{equation}
\sigma(t) = a [1 - \gamma_{SD}(t)] \varepsilon(t) - b \varepsilon(t)^3 + c \varepsilon(t)^5.
\label{eq:nonlinear_stress_app}
\end{equation}
Harmonic boundary forcing $F_{\mathrm{ext},i}(t) = \pm A(t)\sin(\omega t)A_c$ is applied at the end nodes ($i = 0, N$).

Following an abrupt step reduction in driving amplitude from the conditioning pump to the weak probe, the transient mechanical energy of the high-amplitude standing wave decays exponentially according to
\begin{equation}
E_{\mathrm{mech}}(t) \propto e^{-t / t_0}.
\label{eq:energy_decay_app}
\end{equation}
With the mass-damping timescale set to $t_0 = 10~\mu\mathrm{s}$ ($10^{-5}~\mathrm{s}$), over $95\%$ of the transient mechanical ring-down amplitude dissipates within three damping times:
\begin{equation}
t_{\mathrm{ringdown}} \approx 3 t_0 = 30~\mu\mathrm{s},
\label{eq:ringdown_time_app}
\end{equation}
and the strain envelope settles completely to the weak-probe steady state within $\le 100~\mu\mathrm{s}$ (Supplementary Figure~S1b).
In contrast, the relaxation of the internal state variable $\gamma_{SD}(t)$ after the step-down ($\gamma_{\mathrm{eq}}(\varepsilon) \approx 0$) is governed by
\begin{equation}
\frac{\partial \gamma_{SD}(t)}{\partial t} = -\frac{1}{\tau_{SD}}\left(\gamma_{SD}(t) - \gamma_{\mathrm{eq}}(\varepsilon)\right),
\label{eq:gamma_sd_rate_app}
\end{equation}
with $\tau_{SD} = 1000~\mu\mathrm{s}$ ($1~\mathrm{ms}$), establishing a two-order-of-magnitude timescale separation ($\tau_{SD} / t_0 = 10^2$).
As shown in Supplementary Figure~S1c, when the drive amplitude is switched from pump to probe at $t = 5.0~\mathrm{ms}$, the dynamic strain waveform rings down within $\sim 0.1~\mathrm{ms}$, whereas $\gamma_{SD}(t)$ recovers from the $\gamma_{\max} = 0.02$ saturation cap over several milliseconds.
By omitting the initial $500~\mu\mathrm{s}$ following pump termination ($400\text{--}900~\mu\mathrm{s}$, i.e., $50 t_0$) in the two-dimensional recovery analysis of Fig.~\ref{fig:7}, mechanical ring-down transients are completely excluded and the measured resonance recovery reflects pure internal state evolution.

\newpage
\newcommand{\noopsort}[1]{}

\end{document}